\documentclass[preprint,12pt]{elsarticle}

\usepackage[utf8]{inputenc}
\usepackage[T1]{fontenc}
\usepackage{lmodern}

\let\oldtexttt\texttt
\renewcommand{\texttt}[1]{\oldtexttt{\hyphenchar\font=`\-\relax #1}}
\usepackage[english]{babel}
\usepackage{amsmath}
\usepackage{graphicx}
\usepackage{hyperref}
\usepackage{xcolor}
\usepackage{xurl}
\usepackage{tikz}
\usepackage{csquotes}
\usetikzlibrary{arrows.meta, positioning}
\usepackage{subfiles}
\usepackage{indentfirst}
\usetikzlibrary{shapes.geometric, arrows.meta, positioning, calc, fit}
\pgfdeclarelayer{bg}
\pgfsetlayers{bg,main}
\definecolor{tabblue}{HTML}{1F77B4}
\definecolor{taborange}{HTML}{FF7F0E}
\definecolor{tabgreen} {RGB}{44,160,44}
\definecolor{tabred}   {RGB}{214,39,40}
\definecolor{atomorange}{RGB}{230, 130, 40}
\definecolor{centralgreen}{RGB}{80, 120, 60}
\usepackage{enumitem}
\usepackage{overpic}
\usepackage[normalem]{ulem}
\usepackage{listings}
\lstdefinestyle{ini}{
    language={},
    basicstyle=\ttfamily\scriptsize,
    numbers=none,
    frame=single,
    framesep=4pt,
    xleftmargin=6pt,
    xrightmargin=6pt,
    columns=fullflexible,
    keepspaces=true,
    showstringspaces=false,
    moredelim=[s][\color{tabblue}\bfseries]{[}{]},
}
\lstdefinestyle{term}{
    language={},
    basicstyle=\ttfamily\scriptsize,
    columns=fixed,
    basewidth=0.5em,
    keepspaces=true,
    upquote=true,
    numbers=none,
    frame=single,
    framesep=3pt,
    tabsize=4,
    breaklines=true,
    breakindent=2em,
    showstringspaces=false,
}
\usepackage{etoolbox}
\DeclareUnicodeCharacter{0301}{}

\newcounter{bla}

\journal{Computer Physics Communications}
\begin{document}

\begin{frontmatter}


\title{pyKMC: A modular framework for adaptive kinetic Monte Carlo}


\author[a]{Hugo Moison\corref{author}}
\author[b]{Liam Smyth}
\author[b]{Stephen Kerr}
\author[b]{Jake Boudreau}
\author[a]{Eugène Sanscartier}
\author[b,c]{Rohit Goswami}
\author[a]{Marie-Ève Dussault}
\author[b]{Yihang Liu}
\author[a]{Md. Mijanur Rahman}
\author[d]{T.J. Robotham}
\author[e]{Miha Gunde}
\author[d]{Kevin P. Boyle}
\author[a]{Normand Mousseau}
\author[b]{Laurent Karim Béland}

\cortext[author] {Corresponding author.\\\textit{E-mail address:} hugo.moison@umontreal.ca}
\address[a]{Département de physique, Institut Courtois et Regroupement québécois sur les matériaux de pointe, Université de Montréal, Montréal, Québec, Canada}
\address[b]{Department of Mechanical and Materials Engineering, Queen's University, Kingston, Ontario, Canada}
\address[c]{University of Iceland, Reykjavík, Iceland}
\address[d]{CanmetMATERIALS, Natural Resources Canada, Canada}
\address[e]{CNR-IOM, Istituto Officina dei Materiali, SISSA, Trieste, Italy}

\begin{abstract}
Atomistic simulations of thermally activated processes, such as the annealing of radiation damage, must reach time scales far beyond those accessible to molecular dynamics (MD). We present \texttt{pyKMC}, an open-source Python framework for adaptive off-lattice kinetic Monte Carlo (KMC) that builds its event catalog on the fly, without assuming a lattice or a predefined set of mechanisms. Local atomic environments are classified by the topology of their neighbor graphs using NAUTY, so that mechanisms discovered once are reused wherever the same environment recurs. Saddle points are found with the Activation--Relaxation Technique \textit{nouveau} plugin (pARTn) for LAMMPS, symmetry-equivalent events are generated with the Symmetry Operation Finder, and cataloged events are mapped onto the current configuration with the Iterative Rotations and Assignments algorithm, then refined to capture local elastic distortions. Only events contributing significantly to the total rate are refined, basins of low-barrier states are resolved on the fly with a first-passage-time method, and calculations can be restricted to local active volumes. Event searches and refinements are distributed through an MPI manager--worker scheme, and a strategy-pattern architecture allows algorithms and energy backends to be swapped. We validate \texttt{pyKMC} against MD for vacancy diffusion in Fe and Cu, self-interstitial diffusion in Cu, vacancy clustering in Fe, and vacancy--interstitial recombination in Si, reaching millisecond time scales at a fraction of the computational cost of MD. On a Ni benchmark, \texttt{pyKMC} runs 39 times faster than its predecessor, the kinetic ART.
\\ \\
\textit{Keywords}: adaptive kinetic monte carlo, long-timescale simulation, defect kinetics, python \\ 

   \end{abstract}
\end{frontmatter}

\section{\label{section:introduction}Introduction}

Atomistic simulations are an essential component of the materials science toolbox, providing mechanistic insight into processes that are difficult to access experimentally. Molecular dynamics (MD) is the most widely used approach for following the evolution of atomic systems. However, because atomic trajectories must be integrated using femtosecond-scale time steps, conventional MD simulations are generally limited to time scales ranging from tens of nanoseconds to, in favorable cases, a few microseconds, depending on the interatomic potential and available computational resources \cite{voter_extending_2002, PEREZ200979}. This limitation becomes severe when the evolution of a system is governed by rare, thermally activated events. At moderate temperatures, the system spends most of its time vibrating around local energy minima, while the transitions responsible for long-term structural evolution occur too infrequently to be sampled efficiently by MD.

For systems dominated by activated mechanisms, the kinetic Monte Carlo method (KMC) addresses this time-scale limitation by replacing the explicit simulation of atomic vibrations with a stochastic sequence of transitions between metastable states, effectively reducing the sampling of a continuous phase space with that of local minima and saddle points, within the framework of transition state theory \cite{VINEYARD1957121}. When all relevant transition mechanisms and their associated rates are known, KMC can thus extend atomistic simulations over time scales many orders of magnitude longer than those accessible to MD.

Since it was introduced in the 1980's \cite{PhysRevB.34.6819}, KMC has been applied to a broad range of problems in materials science and physical chemistry, including defect diffusion and clustering in metals and alloys~\cite{wirth1997kinetic, martin2005kinetic, soisson2007cu, becquart2010introducing, restrepo2017diffusion, mahmoud2018study, hao2020migration, trochet2015diffusion, trochet2017algorithmic, restrepo2016diffusion, trochet2017energy}, crystal growth~\cite{levi1997theory}, surface evolution~\cite{PhysRevB.34.6819, henkelman2001long}, and heterogeneous catalysis~\cite{sabbe2012first}.

Radiation damage is a particularly important application of rare-event methods. The interaction of energetic particles with a solid generates vacancies, self-interstitial atoms, and more complex defect structures. Their subsequent migration, recombination, trapping, and clustering contribute to the formation of extended defects such as dislocation loops~\cite{osetsky2012atomic} and cavities~\cite{mansur1994theory}, ultimately influencing the evolution of the material's microstructure and properties. While MD is well suited for describing the initial displacement cascade, which develops over picosecond time scales~\cite{nordlund2018primary, beland2016features, beland2016effect}, the subsequent annealing and accumulation of radiation-induced defects, however, occur over much longer time scales. Irradiation experiments, component aging, and materials qualification, remain out of reach of MD, raising the need for methods such as KMC that can provide an important means of investigating how temperature, dose rate, and defect interactions control the long-term evolution of irradiated materials.

Indeed, long-time atomistic simulations provide an important bridge between fundamental defect mechanisms and experimentally observable material behaviours. By following the migration, interaction, and accumulation of defects, KMC simulations help interpret measurements of microstructural evolution and connect atomic-scale processes to macroscopic changes in material properties. Their predictive capability, however, depends on an accurate description of the underlying potential-energy surface and, in particular, of the transition states that determine event rates.

Historically, this requirement has been a major limitation of atomistic KMC. Empirical interatomic potentials may reproduce equilibrium structures and selected material properties while providing a less reliable description of activated configurations that were not included in their parameterization~\cite{malerba2010comparison}. Recent developments in machine-learning interatomic potentials offer a promising route forward. These models can approach first-principles accuracy while retaining a computational cost compatible with simulations containing thousands to millions of atoms, when conditions are favorable~\cite{musaelian2023learning, unke2021machine, deringer2019machine}. They therefore create an opportunity to combine physically accurate energy landscapes with rare-event methods capable of accessing experimentally relevant time scales. Realizing this opportunity requires KMC frameworks that can readily incorporate new interatomic models and discover complex transition mechanisms without assuming that they are known in advance.

Conventional on-lattice KMC represents atomic configurations using a predefined set of lattice sites and evolves the system through a catalogue of prescribed events. This formulation is computationally efficient and can reach large system sizes and long time scales when the relevant defects and transition mechanisms can be enumerated beforehand. Its applicability becomes more limited when defects induce substantial local deformations, when the structure departs from an ideal lattice, or when transitions involve collective atomic rearrangements that are difficult to anticipate. These challenges are particularly important for complex defect clusters, disordered environments, interfaces, alloys, and heavily irradiated materials.

Adaptive KMC (aKMC) methods, first introduced in~\cite{henkelman2001long}, address these limitation by identifying transition mechanisms during the simulation. Several implementations of this method have been developed, including the kinetic Activation Relaxation Technique (k-ART)~\cite{el-mellouhi2008,beland2011, joly2012}, eON~\cite{henkelman1999, henkelman2001long, xu2008adaptive, chill2014eon} and SEAKMC~\cite{xu2012self, liang2023saddle}, and have enabled studies of crystalline and disordered materials. Their underlying algorithms and applications are reviewed below.

Despite their successful applications, existing implementations still present challenges regarding computational efficiency, extensibility and usability. In particular, the coupling between certain algorithmic components and their software implementation can make the integration of new strategies or adaptation of existing methods to different physical systems difficult. The availability of flexible and modular software architectures, together with comprehensive documentation and user guide, remains therefore an important consideration for the development of aKMC methods.

Building on the methodology introduced in k-ART, we present \texttt{pyKMC}, a modular adaptive KMC framework that constructs and updates its event catalogue on the fly. Local atomic environments are classified so that transition mechanisms discovered for one environment can be reused in structurally equivalent environments. Their transition states and energy barriers can then be refined in the current atomic configuration to account for elastic distortions and other variations in the local surroundings. This strategy retains the efficiency gained from catalogue reuse while allowing the system to evolve without being constrained to a fixed lattice or a predetermined set of mechanisms.

\texttt{pyKMC} was designed both as a simulation tool and as a platform for developing and testing new adaptive-KMC algorithms. Its object-oriented Python architecture separates the high-level KMC workflow from the external tools used for energy and force evaluation, saddle-point searches, symmetry analysis, and structural matching. The current implementation interfaces with LAMMPS~\cite{LAMMPS} for energy and force calculations and with pARTn~\cite{poberznik2024} for Activation Relaxation Technique \textit{nouveau} searches. It also uses the Iterative Rotations and Assignments algorithm (IRA)~\cite{Gunde_IRA2021,GUNDE2022100264} to establish correspondences between atomic environments, the Symmetry Operation FInder (SOFI)~\cite{Gunde_2024_sofi} to identify symmetry-equivalent events, and NAUTY~\cite{mckayPracticalGraphIsomorphism2014} to classify graph representations of local environments.

Because saddle-point searches and event refinements account for most of the computational cost but can be performed independently, \texttt{pyKMC} implements an MPI manager--worker architecture to distribute these operations across available resources. Each worker controls a local LAMMPS instance for independent calculations, while a shared LAMMPS instance can use all worker ranks for computationally demanding operations involving the complete system. The framework also includes approaches for treating rapidly interconverting states, restricting calculations to local active volumes, and avoiding unnecessary refinement of events that make negligible contributions to the total transition rate.

In this work, we present the algorithms and software architecture implemented in version 1.0.0 of \texttt{pyKMC} and demonstrate its ability to reproduce atomistic dynamics in systems relevant to radiation damage. Section~\ref{section:akmc_overview} provides an overview of existing aKMC methods. Section~\ref{section:method} describes the general adaptive-KMC methodology and the algorithms used for environment classification, event discovery, event reconstruction, and basin treatment in \texttt{pyKMC}. Section~\ref{section:program_structure} presents the software architecture and parallel implementation. Section~\ref{section:getting_started} presents the basic usage of \texttt{pyKMC}. Selected applications are presented in Section~\ref{section:application} to validates the framework through comparisons with MD for vacancy and self-interstitial diffusion in iron and copper, vacancy clustering in iron, and vacancy--interstitial recombination in crystalline silicon. Finally, Section~\ref{section:roadmap_and_limitation} presents current limitations and outlines ongoing and future developments.

\section{\label{section:akmc_overview}Overview of adaptive KMC methods}

Adaptive KMC (aKMC) implementations, such as k-ART, eON, and SEAKMC, adhere to the same overall procedure, despite differences in how they are implemented and the techniques they employ. For a given atomic configuration, transition mechanisms are first identified to build a list of accessible events. An event is then selected according to its rate and applied to the current configuration. Various strategies are employed to reuse previously identified events and minimize the need for new searches. 

To identify transition mechanisms, and determine first order saddle points, these codes rely on minimum-mode following methods, more specifically, k-ART implements the Activation-Relaxation Technique \textit{nouveau} (ARTn)~\cite{el-mellouhi2008,beland2011,jay2020,gunde2024}, while eON and SEAKMC rely on the Dimer method~\cite{henkelman1999}. Both approaches show similar performances~\cite{beland2015}. Recent developments of SEAKMC also include a machine-learning-based scheme, in which a supervised model, trained on previous searches to predict the saddle point reached from a given initial displacement, is used to generate initial displacements that are more likely to lead to new saddle points~\cite{hayakawa2021atomistic}. 

The main difference between these codes concerns the reuse of previously found events. k-ART relies on a topological description of local atomic environments, using graphs, to identify equivalent structures. When an event is found, it is saved, associated to a topology and reused if the same topology is encountered later during the simulations. Every time a configuration has a new topology, events are searched around the corresponding local atomic environments. It is worth noting that a norm-based approach has also been used to characterize local atomic environments~\cite{williams2023accelerating}.

eON also allows saddle-point searches to be targeted on specific atomic environments. After an event is selected and applied, the saddle points found in the previous state are recycled as initial guesses for the new state and reconverged, while new searches are focused on the region surrounding the atoms displaced by the executed event. 

Regarding SEAKMC, it introduces the concept of active volume, corresponding to a region surrounding defects, where saddle point searches are restricted, reducing the computational cost associated with large systems. Events found in other active volume than the one where an event is applied are recycled. 

Since its introduction, aKMC has been applied to numerous materials problems~\cite{trochet2020off, mousseau2015following, xu2015self}. Early applications, many carried out with EON~\cite{pedersen2010distributed, chill2014eon, chill2014molecular}, focused on surface processes such as Al diffusion and growth on Al(100)~\cite{henkelman2001long} and methanol decomposition on Cu~\cite{xu2009adaptive}. In parallel, an on-the-fly KMC method developed at Loughborough University was used to model thin-film growth and sputtering of metals and TiO$_2$ over experimental time scales~\cite{vernon2011growth, scott2011atomistic, blackwell2012modeling, blackwell2012modelingtio2}. aKMC has also been used extensively to follow the long-time evolution of point defects and their clusters in crystalline materials, including radiation-induced damage in c-Si~\cite{beland2013replenish, trochet2015diffusion}, Fe and Fe-based alloys~\cite{xu2013solving, xu2013cascade, brommer2014, beland2015slow, beland2015interstitial, rahman_ironkart}, and Ni and Ni-based alloys~\cite{mahmoud2018study, lu2016direct, beland2016differences, osetsky2016specific, osetsky2018existence, osetsky2020tunable, saidi2020effect, ferasat2020accelerated, ferasat2021interstitialcy}. k-ART and SEAKMC have also been compared directly on defect evolution in Fe~\cite{beland2015}. aKMC has been applied to more complex systems as well, including grain boundaries in Cu~\cite{pedersen2009long} and Al~\cite{pedersen2009simulations}, phase transformation in Mo~\cite{duncan2016collective}, and surface segregation in PdAu nanoparticles~\cite{li2019adaptive}. Beyond crystalline materials, the approach can handle fully disordered systems such as amorphous and ion-bombarded Si~\cite{joly2013contribution, beland2013long}. Impurity kinetics, such as Li in Si~\cite{trochet2017energy} and C in Fe~\cite{restrepo2016diffusion, restrepo2017diffusion}, have been studied as well. More recently, aKMC was used to compute recombination radii between point defects and defect clusters, with SEAKMC in Fe~\cite{nakashima2015recombination} and with k-ART in fcc and bcc metals~\cite{sun2022statistical, sun2023calculation}. Coupled with MD and on-lattice KMC, aKMC was also used to study surface segregation in binary alloys~\cite{garza2022atomistic}.

Existing aKMC codes thus share a common procedure and workflow, their differences lie primarly in how transition mechnisms are identified, stored and reused. They also differ in their implementation, performance and extensibility. 

\section{\label{section:method}Methods}
The \texttt{pyKMC} package proposes an overall framework to implement an adaptive kinetic Monte Carlo algorithm with on-the-fly cataloging of events. To underline this approach, we first provide a general overview of the crucial steps of the algorithm before describing the specific methods we have retained for the first version of \texttt{pyKMC}. 

\begin{figure}
    \centering
    \includegraphics[scale=0.8]{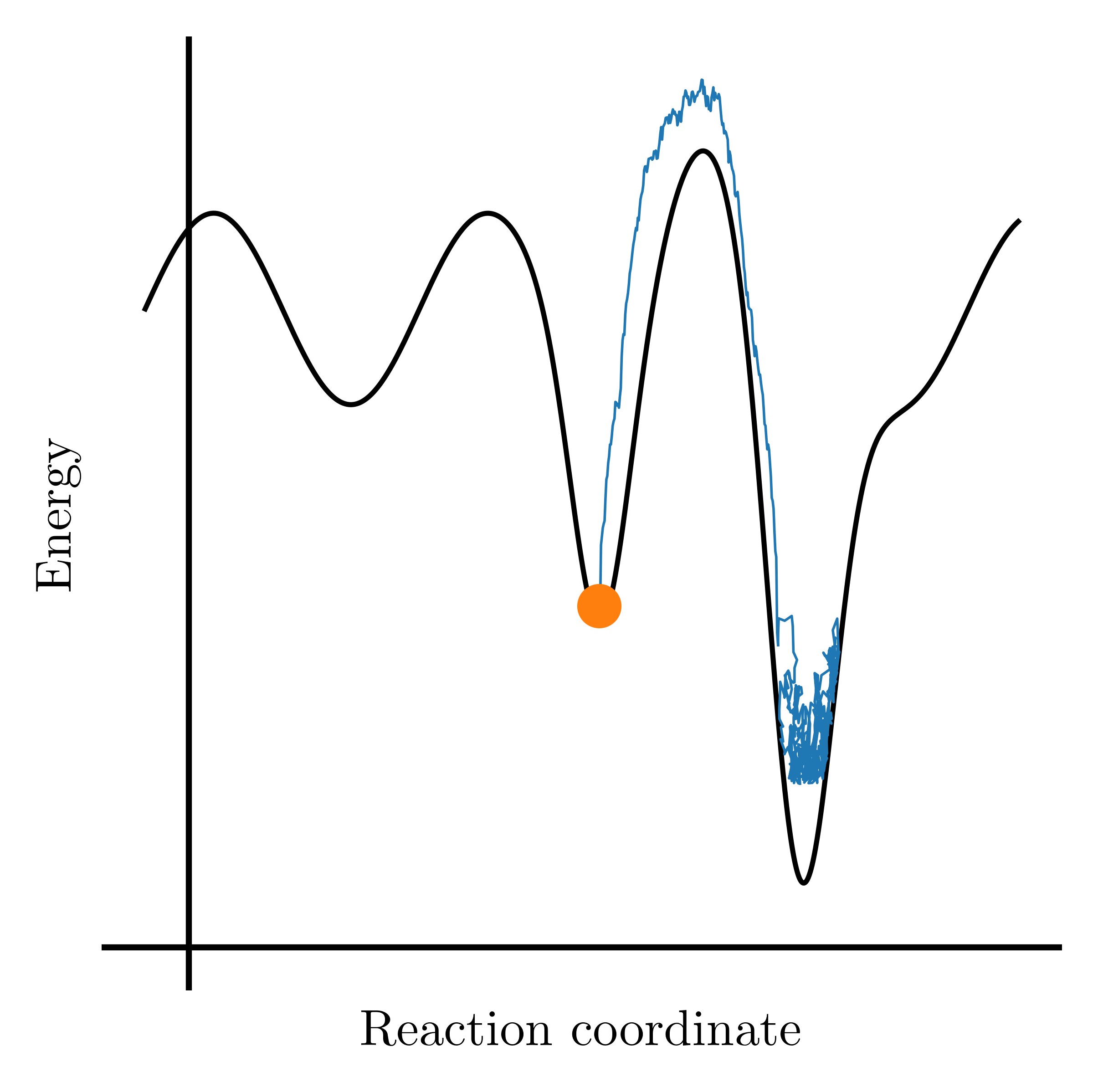}
    \caption{Representation of a path (blue line) on the PES (black line) the system follows to go from one local minimum to another. The system spends enough time in a minimum so it has lost the memory of its previous state.}
    \label{fig:pes_md_transition}
\end{figure}

Before proceeding, it is useful to remember that kinetic Monte Carlo methods are based on a Markovian dynamics construct  that describes the evolution of a system from state to state. Since the construction of Markov chains requires a strict ordering of events, KMC methods are limited to systems with non-diffusive activated dynamics, where energy barriers separating states are sufficiently high with respect to temperature to ensure that the memory of the previous state is fully lost before the system moves on, making the state-to-state transitions uncorrelated (see Fig \ref{fig:pes_md_transition}). This regime corresponds to the one described by Transition State Theory (TST), which offers the means to determine the transition rates between states~\cite{VINEYARD1957121}. 

TST defines the rate $k_i$ associated with each event, $i$, as :
\begin{equation}
    k_i = k_{0}e^{-\frac{dE_i}{k_B T}}
    \label{eq:rate}
\end{equation} 
where $k_{0}$ represents the attempt rate, $dE_i$, the energy barrier, defined as the total configurational energy at the saddle point minus that at the initial minimum, $k_B$ is the  Boltzmann constant, and $T$, the temperature.

The attempt rate, or prefactor, $k_0$, associated with the rate at which the system moves along a direction leading to the saddle point, can be computed exactly through thermodynamical integration or, when the barrier is sufficiently high, using the harmonic approximation. As these calculations are heavy and, for many systems, the distribution of prefactors is relatively narrow, it is often possible to set it as a constant. 

\subsection{\label{subsection:general_algorithm}General algorithm}

After a KMC step, \texttt{pyKMC} must construct the list of all accessible transition events from the new minimum, as well as their associated rates in order to evaluate the rate of escape and select an event with the right probability, when an event is defined by the positions of atoms of the configuration triplet formed by the initial minimum, as well as the connected saddle point and final minimum. 

For relatively simple and highly symmetric systems, it is possible to construct a complete event list and corresponding rate table by inspection. If the system is complex or evolves into new environments, this approach becomes unworkable, and it is necessary to apply systematic search methods to explore the potential energy surface (PES) and find all relevant saddle points connected to the current minimum and construct a table of specific events (see section \ref{subsection:pes_exploratin}). This search, however, is computationally expensive and benefits from the construction of an event catalog that stores previously encountered events associated with a specific local atomic environment (see section \ref{subsection:atomic_environment}).  

In order to make cataloging manageable, \texttt{pyKMC} posits that events are localized, i.e., that they do not involve all atoms as in a phase transition, but a small subset that is spatially concentrated. Therefore, after a KMC step, the local environment around each atom is evaluated. If it corresponds to a state previously found, the events are recalled. If a new local atomic environment is encountered, saddle point searches are launched for this particular environment and stored in the catalog. 

To ensure that long-range elastic deformations are taken into account for the evaluation of the rate (\ref{eq:rate}), the generic events extracted from the catalog are reconstructed on the specific geometry and their saddle point fully relaxed, forming a specific event (see section \ref{subsection:specific_event}). 

With all $Q$ events specific to the current step $n$ identified, \texttt{pyKMC}  selects an event based on the Bortz-Kalos-Lebowitz (BKL) algorithm~\cite{bortz1975new}. We draw a random number $r^{(n)}_1 \in [0,1)$ and select an event $q$ such as : 
\begin{equation}
    \sum_{i=1}^{q-1} k^{(n)}_i \le r_1 k^{(n)}_{tot} \le \sum_{i=1}^{q} k^{(n)}_i
\end{equation}
where $k^{(n)}_{tot}$ is the sum of all rates at step $n$. The associated time step $\Delta t$ follows a Poisson distribution :
\begin{equation}
    \Delta t^{(n)} = - \frac{ln(r_2)}{k^{(n)}_{tot}}
\end{equation}
where $r^{(n)}_2 \in [0,1]$ is a random number. 

We then apply the event, moving the system to the selected new energy minimum, and advance the simulation clock by $\Delta t^{(n)}$. 

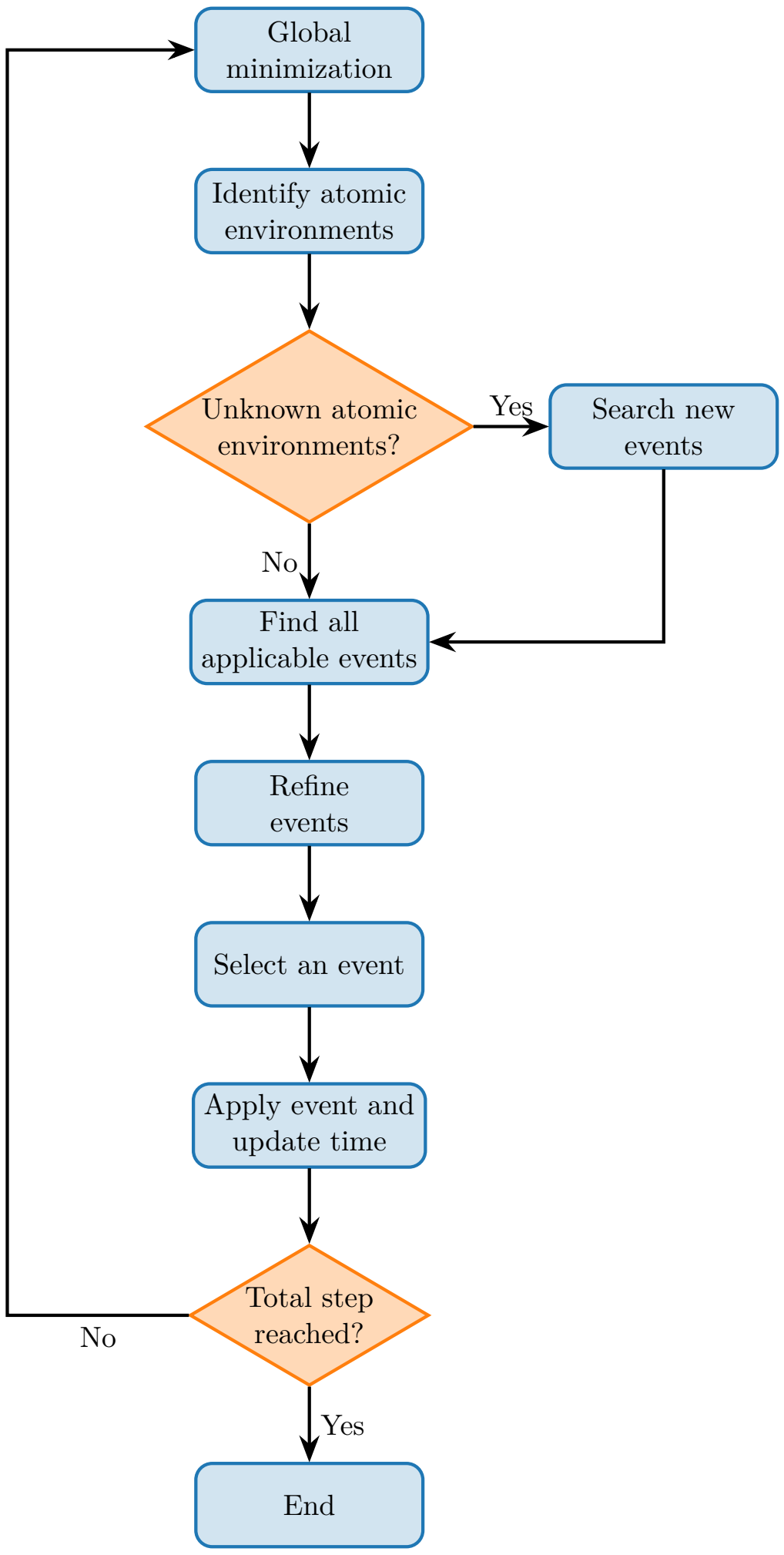
\begin{figure}[htbp]
  \centering
\begin{tikzpicture}[
    scale=0.65, 
    transform shape,
    >=Stealth,
    node distance=1cm and 1cm,
    box/.style={rectangle, rounded corners, thick,
                draw=tabblue, fill=tabblue!20,
                minimum width=3cm, minimum height=1.1cm,
                align=center, font=\small},
    decision/.style={diamond, thick, aspect=1.7,
                     draw=taborange, fill=taborange!30,
                     inner sep=1pt, align=center, font=\small},
    arrow/.style={->, thick},
    lbl/.style={font=\small}
]

\node[box]                       (gm)   {Global\\minimization};
\node[box,  below=of gm]         (iae)  {Identify atomic\\environments};
\node[decision, below=of iae]    (dec1) {Unknown atomic\\environments?};
\node[box,  below=of dec1]       (fae)  {Find all\\applicable events};
\node[box,  below=of fae]        (ref)  {Refine\\events};
\node[box,  below=of ref]        (sel)  {Select an event};
\node[box,  below=of sel]        (app)  {Apply event and\\update time};
\node[decision, below=of app]    (dec2) {Total step\\reached?};
\node[box, below=of dec2]        (end)  {End};

\node[box, right=of dec1]        (sne)  {Search new\\events};

\draw[arrow] (gm)  -- (iae);
\draw[arrow] (iae) -- (dec1);
\draw[arrow] (dec1) -- node[lbl, left]{No} (fae);
\draw[arrow] (fae) -- (ref);
\draw[arrow] (ref) -- (sel);
\draw[arrow] (sel) -- (app);
\draw[arrow] (app) -- (dec2);
\draw[arrow] (dec2) -- node[lbl, right]{Yes} (end);

\draw[arrow] (dec1) -- node[lbl, above]{Yes} (sne);
\draw[arrow] (sne) |- (fae);

\draw[arrow] (dec2.west) -- node[lbl, below]{No} ++(-2.4,0) |- (gm.west);

\end{tikzpicture}
\caption{Schematic representation of \texttt{pyKMC} general algorithm. At each aKMC step, the system is globally minimized and atomic environments are identified. Event searches are launched for any new environment, and the resulting generic events are saved. Applicable events are then refined, and a specific event is selected and applied to the system before the simulation time is updated. The simulation stops after the prescribed number of steps. }
  \label{fig:akmc_algo}
\end{figure}

These elements, detailed in the following sections, can be summarized in this sequence  (see Fig. \ref{fig:akmc_algo}): 
\begin{enumerate}[noitemsep]
    \item Determine atomic environments \label{stepone}
    \item For all new atomic environments, search for new saddle points 
    \item Construct a table of specific events from the generic ones
    \item Select an event 
    \item Update the system and advance time 
    \item go back to \ref{stepone}.
\end{enumerate}

\subsection{\label{subsection:atomic_environment}Defining the atomic environment}

The first operation, after a KMC step, is to evaluate the new atomic environments in order to identify which ones have already been explored and which are new. 

\begin{figure}
    \centering
    \includegraphics[width=0.9\linewidth]{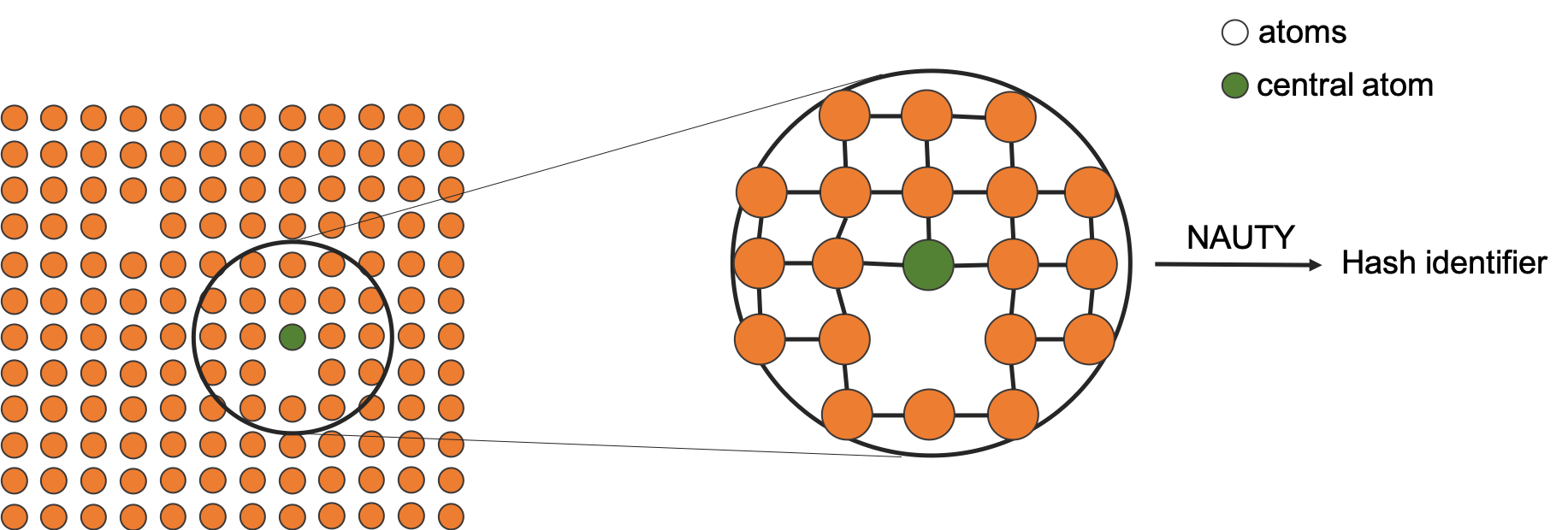}
    \caption{Schematic representation of the use of graphs to characterize the local atomic environment of a central atom. Neighboring atoms in the local atomic environment are connected to form a graph, and NAUTY is then used to obtain a hash of the canonical form of the graph.}
    \label{fig:atomic_environment_graph_nauty}
\end{figure}

The atomic environment of a central atom is characterized by all atoms within a sphere of radius $r_{\mathrm{cut}}$ centered on it. Multiple strategies can be adopted to define a local environment with the purpose of cataloging. The current implementation, following kART~\cite{el-mellouhi2008,beland2011, joly2012}, relies on graph theory. This allows the configuration space to be discretized, making it easy to set up and computationally effective. For each central atom, we identify all those in its local atomic environment and generate a graph formed by undirected edges between first neighbors. Chemistry is also included in the graph in the form of self-loops (zero for element one, one for element two, etc.). The graphs are characterized based on their automorphic group obtained using NAUTY~\cite{mckayPracticalGraphIsomorphism2014}, available as a Python package pyNauty~\cite{Dobsan_Pynauty_2022}, which provides a unique identifier (see Figure \ref{fig:atomic_environment_graph_nauty}).  

The basic hypothesis behind this approach is that two isomorphic graphs that share the same hash are sufficiently constrained by the force-field and the surrounding environment, provided that the encompassing sphere is large enough, to correspond to almost identical local minima with the same list of connected transition points. This correspondence between topology and geometry is not exact. Generally, the event catalog matches, and, as explained below, it is sufficient to reconstruct and relax the saddle points to take into account long-range elastic deformation. 

In some cases, however, the correspondence between topology and geometry is not unique. When small atomic position changes lead to a new topology, for essentially the same geometry, \texttt{pyKMC} simply creates a new entry and launches additional saddle point searches. While this step adds redundant event searches, it has no effect on the kinetics and the validity of the method.

To limit the number of irrelevant searches, atomic configurations are prescreened.  As sampling the energy barriers leading, for example, to the creation of a Frenkel pair in perfectly crystalline regions of the systems is generally not relevant to simulation, identifying topologies associated with all atoms in a system is, in most cases, unnecessary in addition to being costly for large systems. To prevent this calculation and  focus on atoms near defects, pyKMC uses an initial filter to first determine which atoms are in a non-crystalline environment. Two filtering strategies are implemented: the Common Neighbor Analysis (CNA)~\cite{faken1994systematic, tsuzuki2007structural} algorithm, and one based on an extension of it for diamond structured systems~\cite{maras2016global}. Being short range, these methods are significantly cheaper than the application of NAUTY once neighbors are known. 

\begin{figure}[h!]
\centering
\begin{tikzpicture}

  \node (A) at (0, 0)   {\includegraphics[scale=0.16]{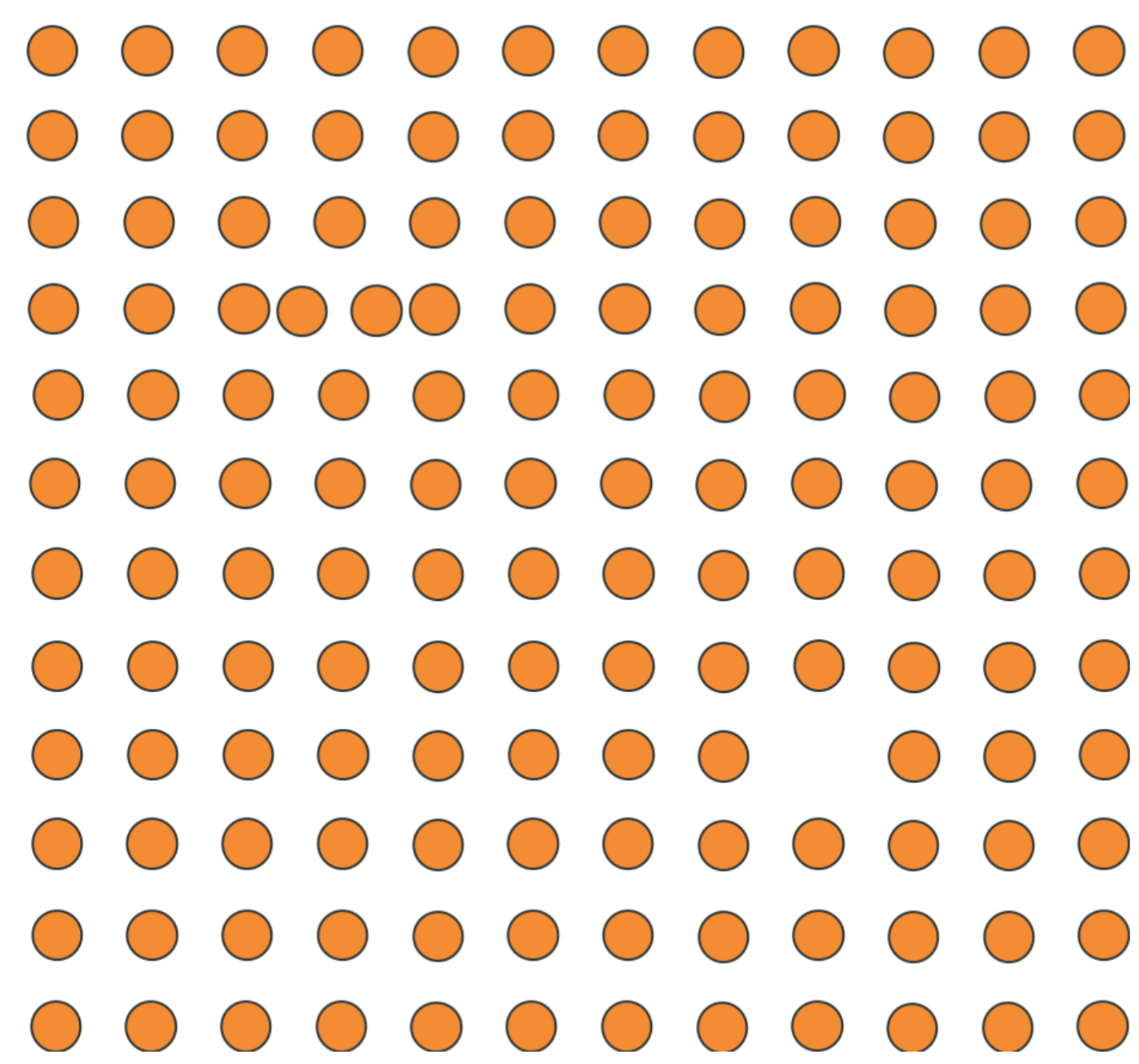}};
  \node (B) at (7, 0)   {\includegraphics[scale=0.16]{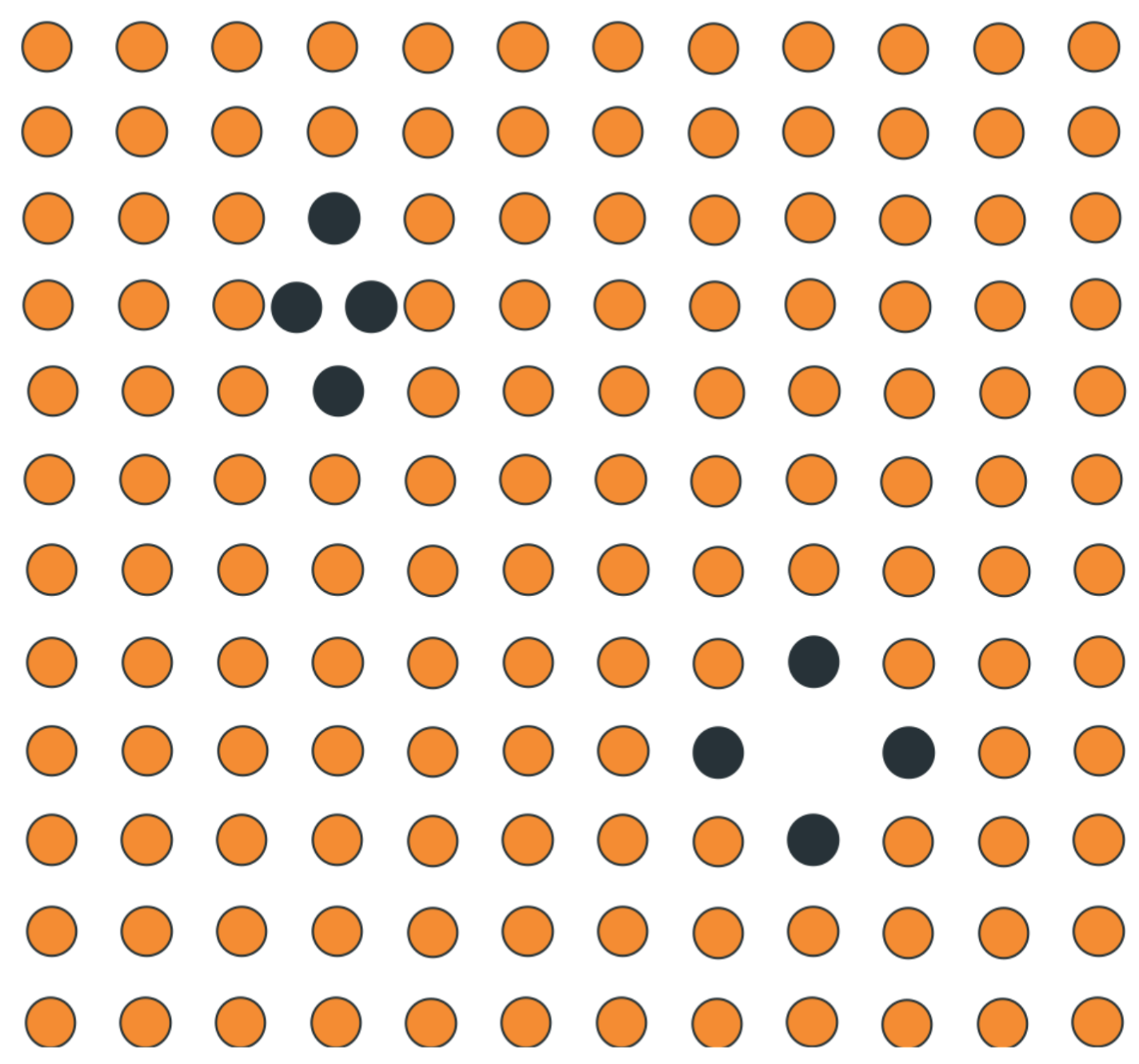}};
  \node (C) at (0, -6)  {\includegraphics[scale=0.16]{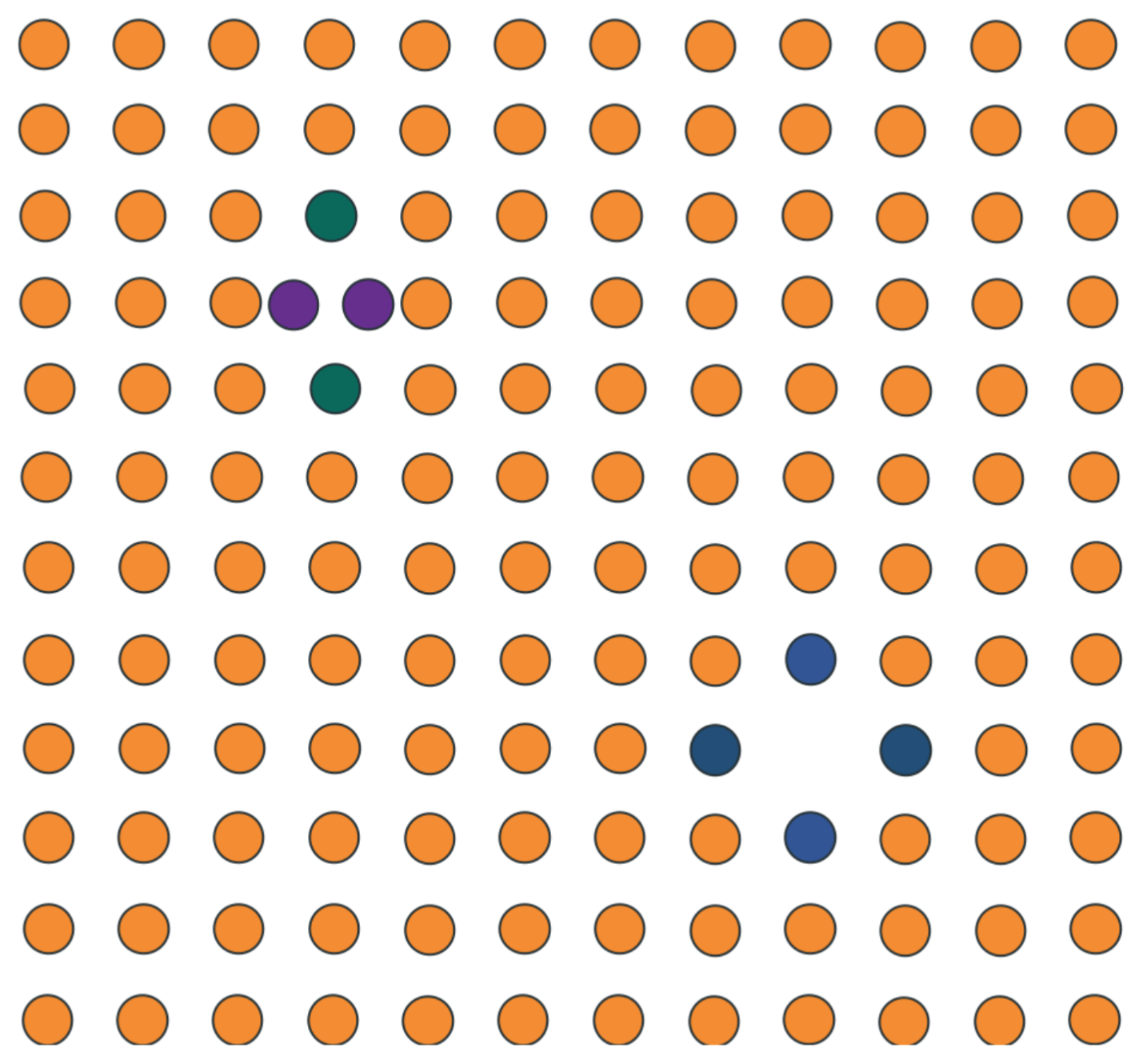}};
  \node (D) at (7, -6)  {\includegraphics[scale=0.16]{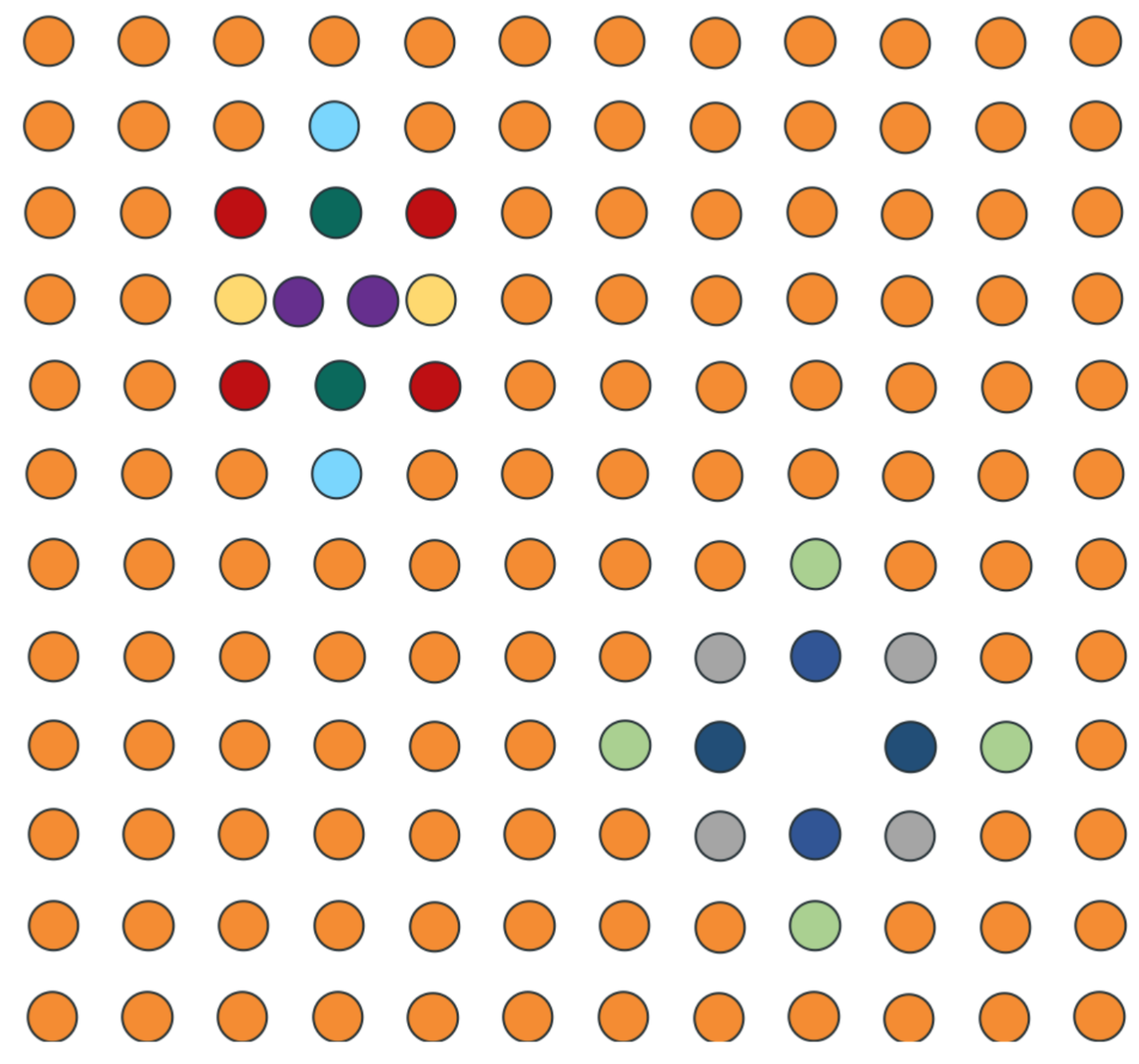}};

  \node[anchor=south west, inner sep=1pt] at (A.north west) {a)};
  \node[anchor=south west, inner sep=1pt] at (B.north west) {b)};
  \node[anchor=south west, inner sep=1pt] at (C.north west) {c)};
  \node[anchor=south west, inner sep=1pt] at (D.north west) {d)};

  \draw[-{Latex}, thick]
    (A.east) -- node[above] {Filter} (B.west);

  \draw[-{Stealth}, thick]
   ([xshift=-0pt] B.south)  -- ++(-0.0, -0.6)        
             -| node[below right, pos=0.25, xshift=-34pt] {Filter+Graph}
    ([xshift=-0pt] C.north);                        

  \draw[-{Stealth}, thick]
    ([xshift=0pt, yshift = -10pt] C.east) -- node[above] {Include} node[below] {neighbors} ([yshift=-10pt] D.west);

\end{tikzpicture}
\caption{Schematic representation of the filtering step used to select atoms with a non-crystalline environment before identifying their local atomic environments. Among all atoms (a), atoms near a defect (in black in b) are first detected using common neighbor analysis (CNA)~\cite{faken1994systematic, tsuzuki2007structural} or the identify diamond structure algorithm~\cite{maras2016global}. The local atomic environment of each of these atoms is then characterized by a graph (c). This graph approach can be extended to include neighboring atoms (d). In c) and d), each color corresponds to a unique graph hash.}
\label{fig:cnagraphfilter}
\end{figure}
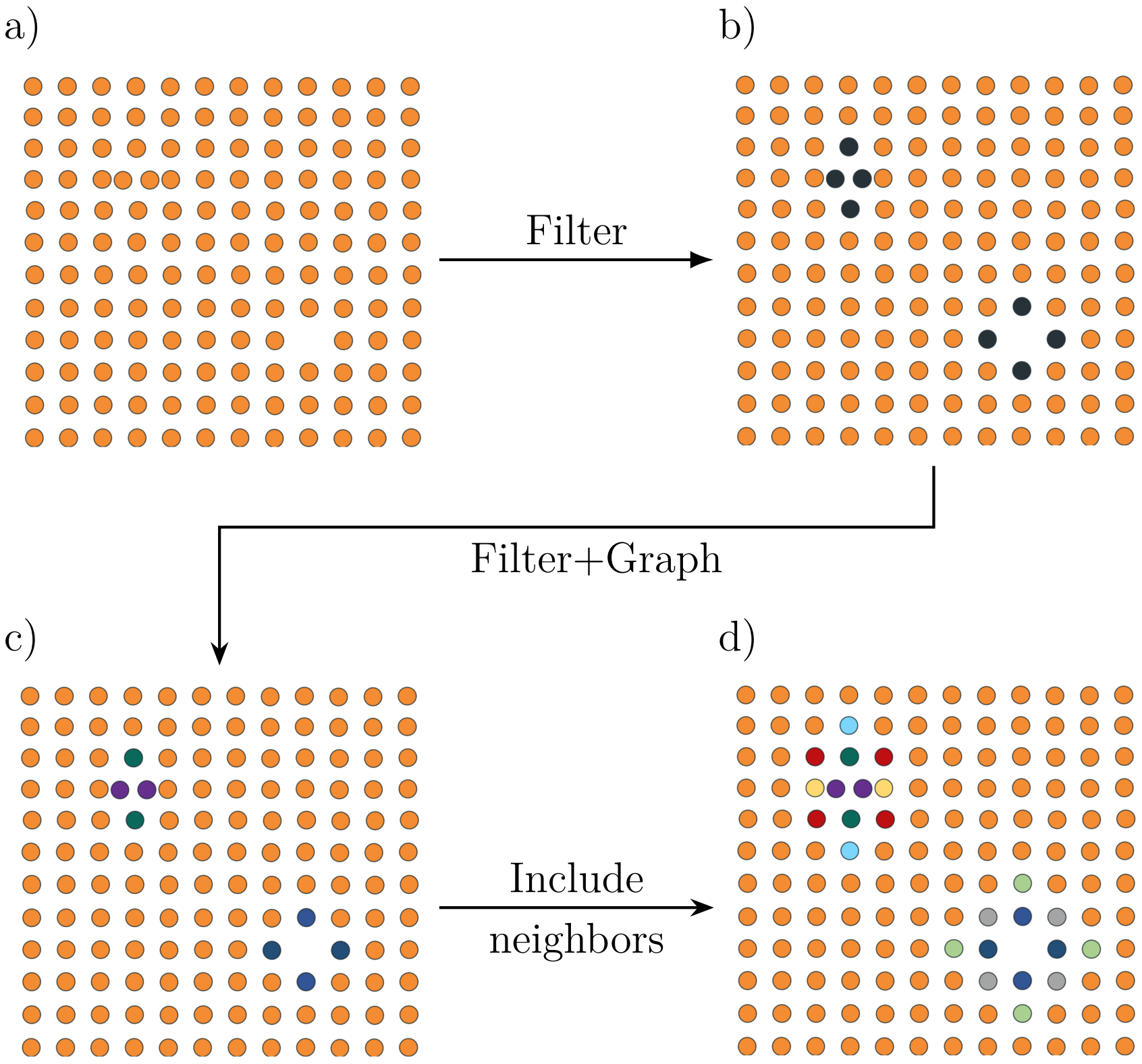

Once atoms in crystalline environments are removed, only atoms within non-crystalline environments undergo a topological characterization.  Since the crystalline filter includes only first- and second-neighbours at best, and relevant events can involve atoms that are several neighbors away from defects, a parameter allows \texttt{pyKMC} to expand the graph approach up to the $n$th neighbors of non-crystalline atoms. A schematic representation of the procedure is presented in Fig. \ref{fig:cnagraphfilter}.

\subsection{\label{subsection:pes_exploratin}Exploration of the potential energy surface}

Saddle point searches, used to populate the catalog as new local atomic environment are encountered, are performed using the ARTn plugin~\cite{poberznik2024}, which implements the latest version of the Activation-Relaxation Technique nouveau (ARTn)~\cite{el-mellouhi2008,beland2011,jay2020,gunde2024} in a very efficient and flexible manner. A general overview of the ARTn plugin algorithm can be found in~\cite{jay2022}, with the latest developments presented in~\cite{gunde2024}. 

Each event is initiated with the random displacement of the central graph atom and its near-neighbors, with the exact size of the region depending on a user-defined cut-off variable. When the direction of curvature becomes negative, the system is pushed along this direction while energy is minimized in the perpendicular hyperplane. The activation stops when forces fall below a set threshold. Once at the saddle point, the system is pushed in both directions along the direction of negative curvature to ensure that the saddle is connected to the initial energy minimum and to identify the final energy minimum. The resulting event is then assigned to the topology associated with the atom that has the largest  displacement between the initial minimum and the saddle point, and is stored as a triplet of local atomic positions at the initial minimum, saddle point, and final minimum, along with the associated energy barrier and rate. 

To avoid duplicates, each generated event is compared with those already associated with the same topology by comparing the displacement matrices between the saddle points.  New events are added to a table. All events in this table are generic events that are fully determined by the local geometry. This table thus constitutes our on-the-fly generated catalog.

While it is not possible to guarantee that all connected first-order saddle points have been found, \texttt{pyKMC} implements three strategies to increase the richness of the catalog. First, the code allows for a predetermined number of random searches around each minimum. Depending on the system, 25 to 50 searches per topology typically ensure that all relevant events, i.e., those within the physical energy range, are found. This number must be validated by looking for the convergence of the event catalog. 

To ensure that all symmetrically equivalent events are captured, the point-group symmetries of the initial minimum are determined with SOFI~\cite{Gunde_2024_sofi}, an efficient algorithm for finding the symmetry operations of an atomic environment. When symmetries are found, the initial generic event and its associated symmetry matrices are stored as a single mechanism. Compared with kART~\cite{el-mellouhi2008,beland2011, joly2012}, this approach yields a more complete event catalog while requiring fewer event searches.

Moreover, to guarantee detailed balance, the reverse event, centered on the atom moving the most between the saddle point and the final minimum, is also automatically added to the catalog.

\subsection{\label{subsection:specific_event}Specific event}

After completing the catalog, we construct a list of all events applicable to the state by going through all graph hashes present in the configuration and their associated atoms. This means that if three atoms share the same topology, the generic events identified for this topology are linked to each of the three atoms and are therefore present three times in the list. 

To take elastic deformations into account, generic events are reconstructed and saddle points refined to reflect local specificity. This operation takes place over five steps: 
\begin{enumerate}[noitemsep]
    \item Find the correspondence between the specific local and generic event environments using the Iterative Rotations and Assignments (IRA) algorithm~\cite{Gunde_IRA2021,GUNDE2022100264}, an efficient shape-matching algorithm that provides rotation, translation, and permutation matrices between two atomic structures.
    \item Using the match made on the initial minimum, move the system to the saddle point using the generic saddle displacements. 
    \item Use ARTn~\cite{el-mellouhi2008,beland2011,jay2020,gunde2024} to correct the saddle positions and energy barrier, following the direction of negative curvature while minimizing in the perpendicular hyperplane until forces are below a set threshold;  this step accounts for elastic deformations from the specific configuration associated with a central atom.
    \item Recalculate the rates with the specific barriers.
    \item When a specific event is selected to be applied, it is complete. From its saddle point, we push in the directions of the initial and final minima and minimize the total energy. We then compare the minima found with the generic event one to ensure that the event is correctly reconstructed. 
\end{enumerate}

Generic events can have energy barriers varying between 0 and 5 eVs or more, with rates varying over several orders of magnitude.
Since events with high barriers have almost no chance of being selected, correcting their energy barrier to account for local elastic deformation has a negligible impact on the total rate. 
To reduce computational expense, we first compute the total rate based on applicable generic events and refine only events that have a minimum probability of contributing to the total rate, set, in this paper, to one in  10,000 or  99.99\% of the total rate.

\subsection{\label{subsection:handling_small_barrier}Handling small barriers}

Rates in kinetic Monte Carlo are dominated by the lowest-energy barriers. In many cases, the system can transition between two or more states, separated by low-energy barriers, which may consume most of the compute time instead of crossing higher and less likely energy barriers that let the system evolve. The transition between these states of similar energy, separated by low energy barriers, are called flickers with the associated states forming a so-called basin. 

 While kART was building basins through complete KMC steps, \texttt{pyKMC} implements an on-the-fly global basin method that allows the basin to be explored in one step and an absorbing state to be selected by applying the First Passage Time Algorithm (FPTA)~\cite{puchala2010energy,ferasat2020accelerated}. This approach considerably accelerates  the procedure allowing the rapid construction of basins containing tens or hundreds of states. 

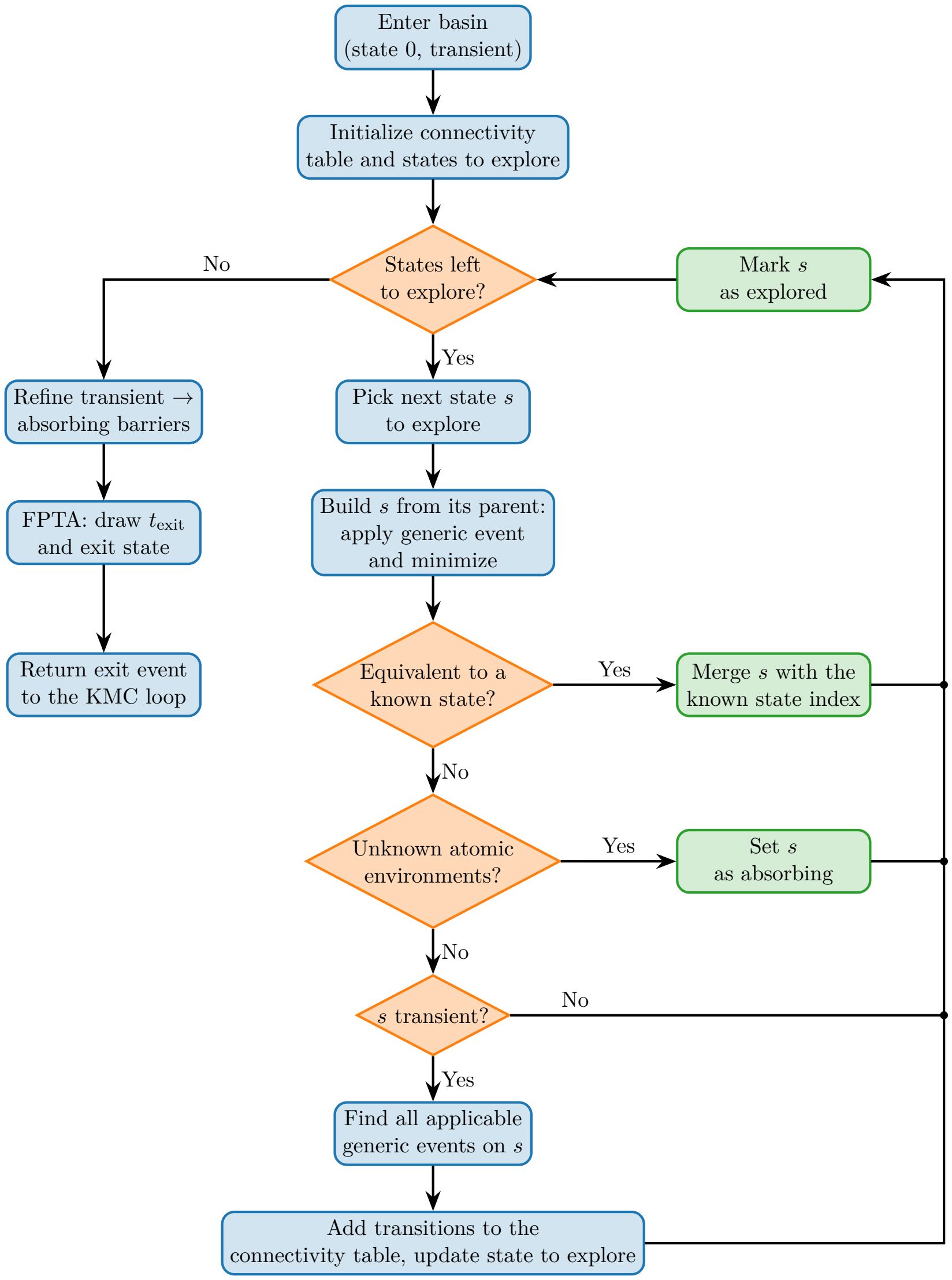
\begin{figure}[htbp]
  \centering
\begin{tikzpicture}[
    scale=0.65,
    transform shape,
    >=Stealth,
    node distance=0.8cm and 1cm,
    box/.style={rectangle, rounded corners, thick,
                draw=tabblue, fill=tabblue!20,
                minimum width=3.4cm, minimum height=1.1cm,
                align=center, font=\small},
    sidebox/.style={box, draw=tabgreen, fill=tabgreen!20},
    decision/.style={diamond, thick, aspect=1.9,
                     draw=taborange, fill=taborange!30,
                     inner sep=1pt, align=center, font=\small},
    arrow/.style={->, thick},
    line/.style={thick},
    lbl/.style={font=\small}
]

\coordinate (L)  at (-5.8,0);   
\coordinate (R)  at ( 6.0,0);   
\coordinate (RR) at ( 9.0,0);   %

\node[box]                        (enter) {Enter basin\\(state $0$, transient)};
\node[box, below=of enter]        (init)  {Initialize connectivity\\table and states to explore};
\node[decision, below=of init]    (dqe)   {States left\\to explore?};
\node[box, below=of dqe]          (pick)  {Pick next state $s$\\to explore};
\node[box, below=of pick]         (rec)   {Build $s$ from its parent:\\apply generic event\\and minimize};
\node[decision, below=of rec]     (known) {Equivalent to a\\known state?};
\node[decision, below=of known]   (env)   {Unknown atomic\\environments?};
\node[decision, below=of env]     (tr)    {$s$ transient?};
\node[box, below=of tr]           (exp)   {Find all applicable\\generic events on $s$};
\node[box, below=of exp]          (upd)   {Add transitions to the\\connectivity table, update state to explore};

\node[sidebox] (mark)  at (R |- dqe)   {Mark $s$\\as explored};
\node[sidebox] (merge) at (R |- known) {Merge $s$ with the\\known state index};
\node[sidebox] (abs)   at (R |- env)   {Set $s$ \\as absorbing};

\node[box] (refa) at (L |- pick)  {Refine transient $\to$\\absorbing barriers};
\node[box] (fpta) at (L |- rec)   {FPTA: draw $t_{\mathrm{exit}}$\\and exit state};
\node[box] (out)  at (L |- known) {Return exit event\\to the KMC loop};

\draw[arrow] (enter) -- (init);
\draw[arrow] (init)  -- (dqe);
\draw[arrow] (dqe)   -- node[lbl, right]{Yes} (pick);
\draw[arrow] (pick)  -- (rec);
\draw[arrow] (rec)   -- (known);
\draw[arrow] (known) -- node[lbl, right]{No}  (env);
\draw[arrow] (env)   -- node[lbl, right]{No}  (tr);
\draw[arrow] (tr)    -- node[lbl, right]{Yes} (exp);
\draw[arrow] (exp)   -- (upd);

\draw[arrow] (dqe.west) -- node[lbl, above]{No} (dqe.west -| L) -- (refa.north);
\draw[arrow] (refa) -- (fpta);
\draw[arrow] (fpta) -- (out);

\draw[arrow] (known.east) -- node[lbl, above]{Yes} (merge.west);
\draw[arrow] (env.east)   -- node[lbl, above]{Yes} (abs.west);

\draw[line] (merge.east) -- (merge.east -| RR);
\draw[line] (abs.east)   -- (abs.east -| RR);
\draw[line] (tr.east)    -- node[lbl, above, pos=0.15]{No} (tr.east -| RR);
\draw[arrow] (upd.east) -- (upd.east -| RR) |- (mark.east);
\fill (merge.east -| RR) circle (2pt);
\fill (abs.east -| RR)   circle (2pt);
\fill (tr.east -| RR)    circle (2pt);

\draw[arrow] (mark.west) -- (dqe.east);

\end{tikzpicture}
\caption{Schematic representation of the basin exploration algorithm in \texttt{pyKMC}. Upon entering the basin, a connectivity table, which records the states and the generic events connecting them, is initialized. The states connected to the current one through all applicable generic events are then marked as states to explore. One of these states is then selected and constructed by applying its associated generic event. Because of symmetries, equivalent states may be encountered, in that case, they are merged. If a state to explore contains an unknown atomic environment, it is marked as transient, since the event catalog is incomplete for this state. Otherwise, absorbing states are marked as explored, while for transient states, the states linked to them through generic events are added to the states to explore. Once the list of states to explore is empty, the exit mechanisms are refined, and an exit state and escape time are determined using the first passage time algorithm (FPTA)~\cite{puchala2010energy, ferasat2020accelerated}. The simulation then returns to the main KMC loop.
}
  \label{fig:basin_algo}
\end{figure}

More specifically, when a selected event has forward (from initial minimum to saddle point) and backward (from final minima to saddle point) energy barriers lower than a certain threshold (defined by a parameter), the system is considered to be in a basin. \texttt{pyKMC} first explores the basin and constructs a table representing the connectivity between states using generic events as follows (see Fig.~\ref{fig:basin_algo}) : 
\begin{enumerate}[noitemsep]
    \item From the current state, directly move to the final minimum associated with the in-basin barrier and minimise the structure;
    \item Check if the state has already been assigned to the basin;
    \item If yes, check if the state is a transient state;
    \item If yes, check whether this state is associated with a topology already present in the catalog; if yes, continue, if no, set the event leading this state as an \textit{exit} or \textit{absorbing} event;
    \item Recover all generic events associated with the topology, and add an entry to the connectivity table with information about the event connecting the two states;
    \item Identify all events meeting the in-basin criteria (forward and backward activation energy below a threshold);
    \item Go to a state connected to the current state by an in-basin barrier, using generic event positions; 
    \item Perform a minimization;
    \item Continue until all states in the basin have been explored.
\end{enumerate}

Once the exploration is done, events leading to an absorbing state are refined, and the connectivity table is updated. This final version of the table is used in the absorbing Markov chain matrix. We then follow the method explained in~\cite{puchala2010energy, ferasat2020accelerated}, in order to solve the master equation, obtain the first passage time and select the exit event.  

The previously selected event is replaced by the event leading to an absorbing state selected by the algorithm.

\subsection{\label{subsection:active_volume}Active volumes}
Since events are local and involve a subset of atoms, calculating the forces acting on all atoms during the search for an event or its refinement can be unnecessarily costly, especially for large systems. 

As with kART~\cite{joly2012}, \texttt{pyKMC} offers the option to define an active volume around the central atom of the local environment considered during an event search or refinement, such that the computational cost of these operations becomes system-size independent.  

The active volume is defined as a sphere of a specified radius around the central atom. All atoms within this sphere are considered mobile. To ensure continuity, this region is surrounded by a spherical shell with a radius greater than the cutoff radius of the potential used. Atoms in this buffer are kept fixed and serve only to ensure that forces on the atoms in the central region are correct. When active volumes are used, each time pARTn is called for an event search or refinement, the system is reset in LAMMPS, and all atoms that are not part of the active volume are removed.
To avoid the build-up of errors due to long-range elastic deformations, the system is fully relaxed before every KMC step. 

While the size of the active volume must be determined for each system in order to ensure that the impact on event barriers is negligible, in practice, active regions of 1000 to 2000 atoms typically produce minimal errors.

\section{\label{section:program_structure}Program structure}

The \texttt{pyKMC} package is an object-oriented program. Each necessary tool and feature is a singular and — if practically feasible — independent module. Each part of the algorithm described in the previous section is therefore implemented as a separate module with components, \texttt{RateConstant}, \texttt{AtomicEnvironment}, \texttt{EventSearch},  \texttt{ReferenceEventTable}, \texttt{Refinement}, \texttt{Basin}, \texttt{ActiveEventTable}, and \texttt{ActiveVolume} integrated through APIs that are used by the main KMC module to form the core KMC loop. \texttt{pyKMC} also relies on other necessary components such as \texttt{Config}, \texttt{Engine}, \texttt{Manager}, \texttt{System}, \texttt{NeighborList} and \texttt{Results}, that perform various tasks to characterize the structure, introduce options, manage output and schedule tasks.

\subsection{\label{subsection:architecture}Architecture} 

While the previous section describes the current algorithm and the choices that have been made, several steps of the algorithm could be performed by other valid specific algorithms. For example, the event searches rely on the ARTn method~\cite{barkema1996,malek2000}, but one might want to use the Dimer method~\cite{henkelman1999}.

\begin{figure*}
    \centering
    \resizebox{\textwidth}{!}{%
\begin{tikzpicture}[
    node distance = 11mm and 20mm,
    facade/.style = {draw=tabblue, fill=tabblue!15, text=tabblue!30!black,
                     rounded corners=8pt, font=\small\bfseries, align=center,
                     inner sep=7pt, minimum height=44pt, text width=115pt},
    abc/.style    = {draw=taborange!80!black, fill=taborange!22, text=taborange!35!black,
                     rounded corners=8pt, font=\small\bfseries, align=center,
                     inner sep=7pt, minimum height=48pt, text width=100pt},
    strat/.style  = {draw=tabgreen, fill=tabgreen!22, text=tabgreen!20!black,
                     rounded corners=8pt, font=\small\bfseries, align=center,
                     minimum width=70pt, minimum height=34pt},
    cfg/.style    = {draw=tabred!85!black, fill=tabred!15, text=tabred!30!black,
                     rounded corners=8pt, font=\small\bfseries, align=center,
                     inner sep=6pt, minimum height=34pt, text width=142pt},
    dots/.style   = {strat, minimum width=22pt, minimum height=26pt, text=gray},
    arr/.style    = {-{Stealth[length=5pt]}, draw=black!55, line width=1.3pt},
  ]
  \node[facade] (create) {FacadeXxx.create(\\params,\\ strategy\_name)};
  \node[facade, right=of create] (facade)
        {FacadeXxx(params, strategy)\\[3pt]\normalfont\small exposes stable API\,/\,holds data};
  \node[abc, right=32mm of facade] (abc)
        {XxxStrategy ABC\\ name:\,str\\ @abstractmethod};
  \node[strat, above right=6mm and 26mm of abc] (s1) {Strategy1};
  \node[strat, right=26mm of abc]               (s2) {Strategy2};
  \node[dots,  below right=6mm and 26mm of abc] (d)  {$\cdots$};
  \node[cfg, right=22mm of s1] (c1) {Strategy1Config(Protocol)};
  \node[cfg, right=22mm of s2] (c2) {Strategy2Config(Protocol)};
  \draw[arr] (create) -- (facade);
  \draw[arr] (facade) -- (abc);
  \draw[arr] (abc.east) to[out=35,  in=180] (s1.west);
  \draw[arr] (abc.east) --                   (s2.west);
  \draw[arr] (abc.east) to[out=-35, in=180] (d.west);
  \draw[arr] (s1) -- (c1);
  \draw[arr] (s2) -- (c2);
  \begin{pgfonlayer}{bg}
    \node[fill=black!5, rounded corners=6pt, inner sep=11mm,
          fit=(abc)(s1)(s2)(d)] (reg) {};
  \end{pgfonlayer}
  \node[anchor=north, font=\small\bfseries, text=black!70]
        at ([yshift=-4mm]reg.north) {strategy registry with auto-discovery};
        \end{tikzpicture}}
\caption{Strategy pattern, to which every \texttt{pyKMC} component admitting several interchangeable implementations is being migrated. Users interact with a facade class, \texttt{FacadeXxx}, which holds the data, exposes a stable API, and delegates the actual computation to the selected strategy. The factory method \texttt{FacadeXxx.create(params, strategy\_name)} looks up the requested implementation by its \texttt{name} in a registry and returns a \texttt{FacadeXxx} instance. All strategies inherit from a common base class, \texttt{XxxStrategy}, which defines the required abstract methods. Strategies are registered automatically upon definition, so adding a new method requires no change to the facade or to user code. Each strategy also declares the parameters it needs through a \texttt{Config} protocol, so that any configuration object providing the matching attributes can be passed in.}
    \label{fig:strategy_pattern}
\end{figure*}
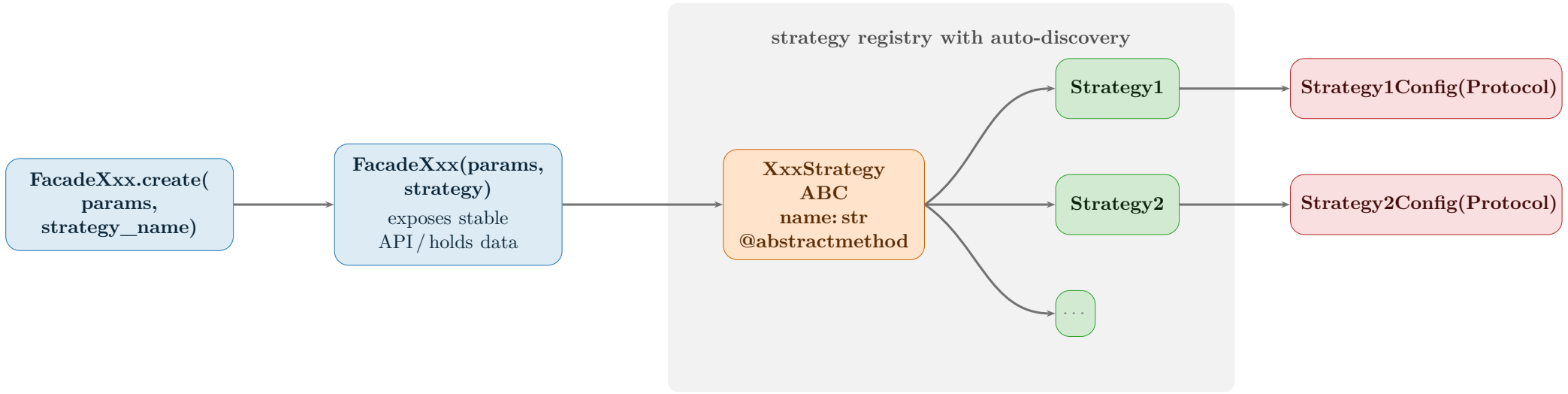

To help developers integrate different approaches for the various tasks that support the basic algorithm, \texttt{pyKMC} uses strategy patterns. Morever, these modules are being migrated into a common facade-strategy pattern where modules are built around two components: a facade object, which is the user-facing API used by \texttt{pyKMC}, and a strategy object, which inherits from an abstract base class and implements the specific method (see Fig.\ref{fig:strategy_pattern}). Modules using this interface rely on core components defining all the plumbing to allow the same structure and autodiscovery, considerably lowering the cost of switching core algorithms in \texttt{pyKMC}, facilitating development and testing. It also makes it straightforward to replace performance-critical parts with C++ or Fortran implementations if needed.

\subsection{\label{subsection:parallelization}Parallelization}
\subsubsection{Energy and forces Engine} 

\begin{figure*}
    \centering
    \resizebox{\textwidth}{!}{%
\begin{tikzpicture}[
    root/.style   = {draw=taborange!80!black, fill=taborange!22, text=taborange!40!black,
                     rounded corners=6pt, font=\small\bfseries, align=center,
                     inner sep=7pt, minimum height=1cm},
    engine/.style = {draw=tabgreen, fill=tabgreen!22, text=tabgreen!25!black,
                     rounded corners=6pt, font=\small\bfseries, align=center,
                     inner sep=7pt, minimum width=2.4cm, minimum height=1cm},
    cfg/.style    = {draw=tabred!85!black, fill=tabred!15, text=tabred!35!black,
                     rounded corners=6pt, font=\small\bfseries, align=center,
                     inner sep=7pt, minimum height=0.9cm},
    ext/.style    = {draw=tabblue, fill=tabblue!15, text=tabblue!35!black,
                     rounded corners=6pt, font=\small\bfseries, align=center,
                     inner sep=7pt, minimum height=1cm},
    dots/.style   = {draw=gray, fill=black!8, text=gray, rounded corners=5pt,
                     minimum width=0.9cm, minimum height=0.8cm, font=\small},
    panel/.style  = {draw=black!15, fill=black!4, rounded corners=8pt, inner sep=7mm},
    title/.style  = {font=\small\bfseries, text=black!70, anchor=north},
    arr/.style    = {-{Stealth[length=5pt]}, draw=black!55, line width=1pt, rounded corners=3pt},
    extends/.style= {-{Triangle[open,length=6pt,width=7pt]}, draw=black!55,
                     line width=0.9pt, dashed},
    chip/.style   = {fill=black!5, inner sep=1.5pt, font=\scriptsize, text=black!70},
  ]

  \node[root]   (engine) at (3.7,13)  {Engine\\ @abstractmethod\\ results: rank 0 only};
  \node[engine] (xxx)    at (1.2,10)  {XxxEngine\\ name = 'xxx'};
  \node[dots]   (d1)     at (3.7,10)  {$\cdots$};
  \node[engine] (yyy)    at (6.2,10)  {YyyEngine\\ name = 'yyy'};
  \node[cfg]    (xcfg)   at (1.2,7.6) {XxxConfig(Protocol)};
  \node[cfg]    (ycfg)   at (6.2,7.6) {YyyConfig(Protocol)};

  \node[root] (eext)  at (17.3,13)  {EngineExtension\\ attached via\\ engine.register()};
  \node[ext]  (ext1)  at (12.9,8.8) {YyyEngineExtension1\\ my\_ext1method1\\ my\_ext1method2};
  \node[ext]  (ext2)  at (17.6,8.8) {YyyEngineExtension2\\ my\_ext2method1};
  \node[dots] (d2)    at (20.6,8.8) {$\cdots$};

  \draw[arr] (engine.south) to[out=-150,in=90] (xxx.north);
  \draw[arr] (engine.south) to[out=-90, in=90] (d1.north);
  \draw[arr] (engine.south) to[out=-30, in=90] (yyy.north);
  \draw[arr] (xxx.south) -- (xcfg.north);
  \draw[arr] (yyy.south) -- (ycfg.north);

  \draw[arr] (eext.south) to[out=-150,in=90] (ext1.north);
  \draw[arr] (eext.south) to[out=-90, in=90] (ext2.north);
  \draw[arr] (eext.south) to[out=-30, in=90] (d2.north);

  \draw[extends] (ext1.west) to[out=180,in=-15]
        node[chip, pos=0.5]{extends} ([yshift=-2mm]yyy.east);
  \draw[extends] (ext2.north west) to[out=150,in=10]
        node[chip, pos=0.8]{extends} ([yshift=2mm]yyy.east);

  \coordinate (topL) at ([yshift=6mm]engine.north);
  \coordinate (topR) at ([yshift=6mm]eext.north);
  \begin{pgfonlayer}{bg}
    \node[panel, fit=(engine)(xxx)(d1)(xcfg)(yyy)(ycfg)
                     (topL)(topR -| engine)(ext1.south -| xcfg)] (Lp) {};
    \node[panel, fit=(eext)(ext1)(ext2)(d2)
                     (topR)(topL -| eext)(xcfg.south -| eext)] (Rp) {};
  \end{pgfonlayer}
  \node[title] at ([yshift=-3mm]Lp.north) {engine registry (autodiscovered)};
  \node[title] at ([yshift=-3mm]Rp.north) {extensions (optional, engine-specific)};

\end{tikzpicture}%
}
    \caption{Architecture of the engine component in \texttt{pyKMC}.
Left: all backends derive from the abstract \texttt{Engine} base class,
which defines the required interface (abstract methods) and ensures that results
are returned on MPI rank~0 only (where the main KMC loop is running). Each concrete engine (e.g. \texttt{XxxEngine},
\texttt{YyyEngine}) is identified by a unique \texttt{name}. Engines are
discovered automatically at runtime. Each one is configured through its own
\texttt{Config} object, defined as a \texttt{Protocol}.
Right: features that need operations beyond the common interface can
use optional, engine-specific extensions. An \texttt{EngineExtension} subclass
adds new methods to an existing engine (dashed arrows, \enquote{extends}) and is
attached with \texttt{engine.register()}. This keeps the core interface minimal while new backends and specialised capabilities can be added without modifying the main code.}
    \label{fig:engine}
\end{figure*}
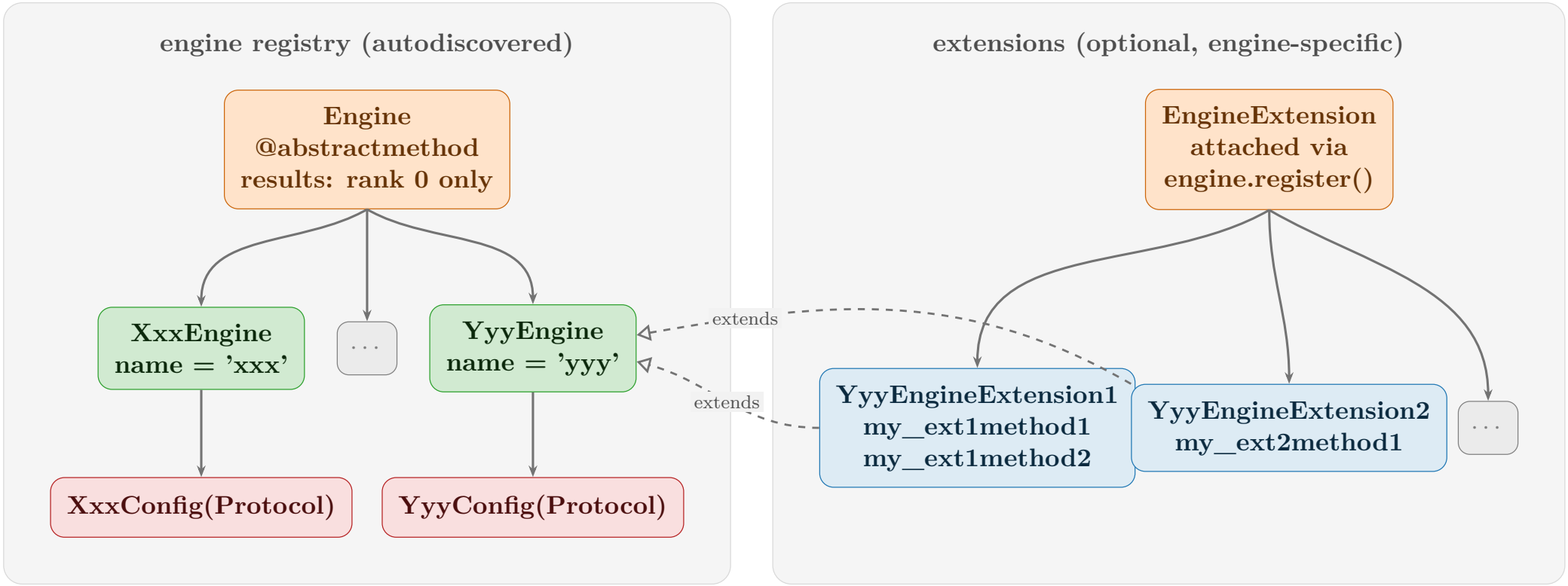

During the simulation, the computationally intensive steps are associated with energy and force evaluations and are performed during the minimization, event search, and refinement steps. For these operations, \texttt{pyKMC} uses computational backends which, at the moment, only include LAMMPS. An \texttt{Engine} component exposes mandatory abstract methods that each specific backend should use, allowing developers to implement a different backend if necessary (see Fig \ref{fig:engine}). 

It is also possible to implement specific operations by adding either this operation  to the backend or by using the provided extension mechanism. This later approach has the advantage that the extension registers itself at construction time, directly exposing its public methods (see Fig. \ref{fig:engine}). 

\subsubsection{Manager}

Even if the \texttt{Engine} component can be used standalone, it is designed to be used by the \texttt{Manager}, which ensures efficient use of computer time. 

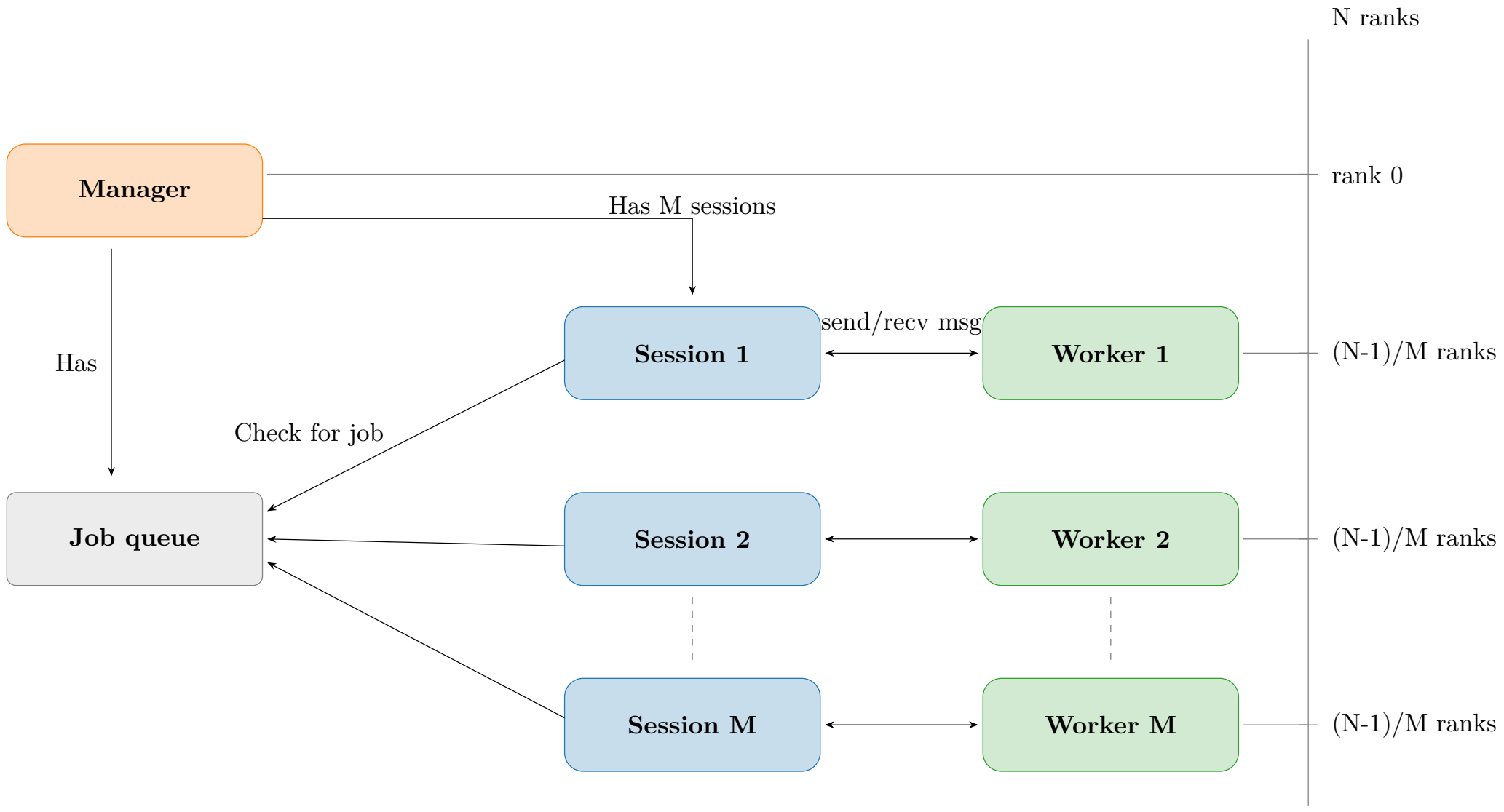
\begin{figure*}
    \centering
    \resizebox{\textwidth}{!}{
\begin{tikzpicture}[
    x=1pt, y=-1pt,
    arr/.style  = {-{Stealth[length=4pt]}, thin},
    darr/.style = {{Stealth[length=4pt]}-{Stealth[length=4pt]}, thin},
    manager/.style = {draw=taborange, fill=taborange!25, rounded corners=8pt,
                      minimum width=110pt, minimum height=40pt, font=\small\bfseries},
    session/.style = {draw=tabblue, fill=tabblue!25, rounded corners=8pt,
                      minimum width=110pt, minimum height=40pt, font=\small\bfseries},
    worker/.style  = {draw=tabgreen, fill=tabgreen!22, rounded corners=8pt,
                      minimum width=110pt, minimum height=40pt, font=\small\bfseries},
    queue/.style   = {draw=gray, fill=gray!15, rounded corners=4pt,
                      minimum width=110pt, minimum height=40pt, font=\small\bfseries},
]

\node[manager] at (85,95)   (manager) {Manager};
\node[queue]   at (85,245)  (queue)   {Job queue};
\node[session] at (325,165) (s1)      {Session 1};
\node[session] at (325,245) (s2)      {Session 2};
\node[session] at (325,325) (s3)      {Session M};
\node[worker]  at (505,165) (w1)      {Worker 1};
\node[worker]  at (505,245) (w2)      {Worker 2};
\node[worker]  at (505,325) (w3)      {Worker M};

\draw[thin,gray] (590,30) -- (590,360);
\node[font=\small, anchor=west] at (596,20) {N ranks};

\draw[thin,gray] (142,88) -- (590,88);
\draw[thin,gray] (586,88) -- (594,88);
\node[font=\small, anchor=west] at (596,88) {rank 0};

\foreach \y in {165,245,325}{
    \draw[thin,gray] (562,\y) -- (590,\y);
    \draw[thin,gray] (586,\y) -- (594,\y);
    \node[font=\small, anchor=west] at (596,\y) {(N-1)/M ranks};
}

\draw[arr] (75,120) -- (75,218)
    node[midway, left=2pt, font=\small] {Has};

\draw[arr] (140,107) -- (325,107) -- (325,140)
    node[pos=0.25, above=6pt, font=\small] {Has M sessions};

\draw[arr] (270,168) -- (142,233);
\draw[arr] (270,248) -- (142,245);
\draw[arr] (270,322) -- (142,255);
\node[font=\small] at (160,200) {Check for job};

\draw[dashed,gray] (325,270) -- (325,300);
\draw[dashed,gray] (505,270) -- (505,300);

\foreach \y in {165,245,325}{
    \draw[darr] (382,\y) -- (448,\y);
}
\node[font=\small] at (415,152) {send/recv msg};

\end{tikzpicture}}
    \caption{\texttt{Manager} architecture used in \texttt{pyKMC}. The \texttt{Manager} lives on rank~0
and owns a job queue and M \texttt{Session} objects. Each \texttt{Session} is paired with
one dedicated worker, a group of $(N-1)/M$ MPI ranks. When its worker is idle,
a session takes the next job from the queue, sends it to the worker, and
waits for the result, which it returns to the manager. Since the M sessions
run independently, up to M jobs execute concurrently across the $(N-1)$ ranks.}
    \label{fig:master_worker_scheme}
\end{figure*}

Although, as a Markov chain implementation, the KMC algorithm is inherently sequential, searches and refinements are independent and constitute one of the main bottlenecks of the algorithm. To reduce this bottleneck, \texttt{pyKMC} implements an MPI manager-worker structure. A user-facing interface, the \texttt{Manager} object, is used for submitting operations. A \texttt{Session} object handles communication between the \texttt{Manager} and a single \texttt{Worker} object, which is responsible for broadcasting and dispatching MPI requests (see Fig.~\ref{fig:master_worker_scheme}). \par

In \texttt{pyKMC}, this structure is used to run multiple \texttt{Engine} instances, operating independently, one per worker, corresponding to what we call 'local mode'. When, during the simulation, several searches or refinements are necessary, a job is created and placed in the manager’s job queue. When a worker is available, the job is sent to it. The worker is then responsible for communicating with other ranks of its sub-communicator.
Beyond this basic use, the structure is extended to address two problems specific to \texttt{pyKMC}. Each \texttt{Worker} normally runs an \texttt{Engine} instance containing a subset of atoms (when using active volumes) and so runs on a small number of cores. When a full system operation is needed, e.g., a global minimization, performing it on one of these \texttt{Engine} instances is inefficient for large systems. Furthermore, some pure Pythonic operations are also worth parallelizing.

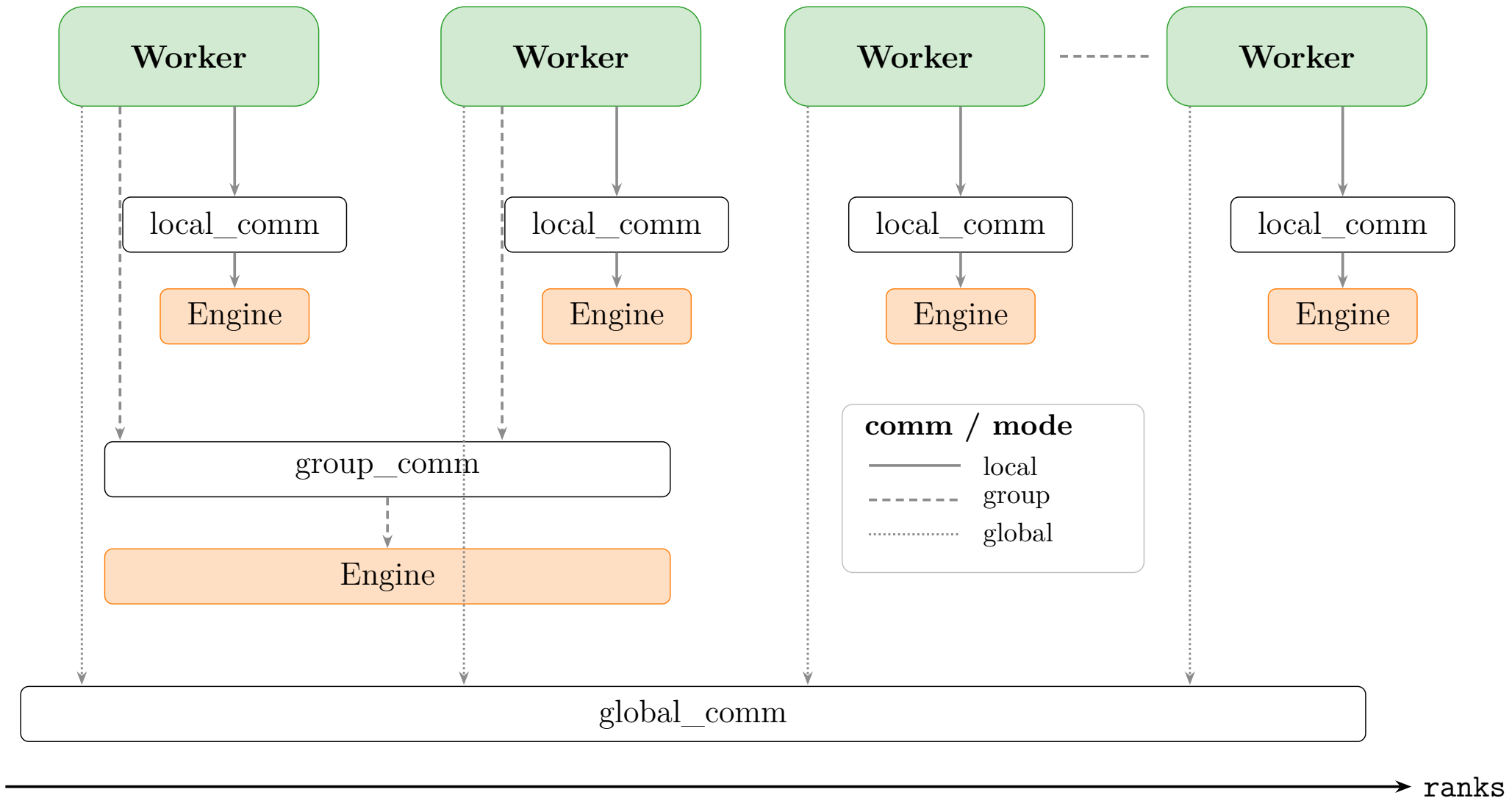
\begin{figure*}
    \centering
    \resizebox{\textwidth}{!}{
    \begin{tikzpicture}[
    worker/.style = {draw=tabgreen,  fill=tabgreen!22, rounded corners=9pt,
                     minimum width=3.4cm, minimum height=1.3cm, font=\bfseries},
    comm/.style   = {draw=black,  fill=white, rounded corners=3pt,
                     minimum height=0.72cm, inner xsep=10pt},
    lammps/.style = {draw=taborange,  fill=taborange!25, rounded corners=3pt,
                     minimum height=0.72cm, inner xsep=10pt},
    loc/.style    = {-{Stealth[length=5pt]}, draw=black!45, line width=1pt},
    grp/.style    = {-{Stealth[length=5pt]}, draw=black!45, line width=1pt, densely dashed},
    glob/.style   = {-{Stealth[length=5pt]}, draw=black!45, line width=0.8pt, densely dotted},
  ]
 
  \node[worker] (w1) at (3,10)    {Worker};
  \node[worker] (w2) at (8,10)    {Worker};
  \node[worker] (w3) at (12.5,10) {Worker};
  \node[worker] (w4) at (17.5,10) {Worker};
  \draw[black!45, densely dashed, line width=1pt] (14.4,10) -- (15.6,10); 
 
  \foreach \w/\x in {w1/3, w2/8, w3/12.5, w4/17.5}{
    \node[comm]   (lc-\w) at (\x+0.6,7.8) {local\_comm};
    \node[lammps] (lm-\w) at (\x+0.6,6.6) {Engine};
  }
 
  \node[comm]   (gcomm) at (5.6,4.6) [minimum width=7.4cm] {group\_comm};   
  \node[lammps] (glm)   at (5.6,3.2) [minimum width=7.4cm] {Engine};
 
  \node[comm] (gl) at (9.6,1.4) [minimum width=17.6cm] {global\_comm};
 
  \draw[-{Stealth[length=6pt]}, line width=1pt] (0.6,0.45) -- (19.0,0.45)
        node[right, font=\ttfamily] {ranks};
 
  \foreach \w/\x in {w1/3, w2/8, w3/12.5, w4/17.5}{
    \draw[loc] (\x+0.6,9.35) -- (lc-\w.north);       
    \draw[loc] (lc-\w.south) -- (lm-\w.north);       
  }
 
  \draw[grp] (3-0.9,9.35) -- (3-0.9,4.98);           
  \draw[grp] (8-0.9,9.35) -- (8-0.9,4.98);           
  \draw[grp] (gcomm.south) -- (glm.north);           
 
  \foreach \x in {3,8,12.5,17.5}{
    \draw[glob] (\x-1.4,9.35) -- (\x-1.4,1.78);      
  }
 
  \begin{scope}[shift={(11.9,4.2)}]
    \draw[draw=black!25, fill=white, rounded corners=4pt] (-0.35,-0.95) rectangle (3.6,1.25);
    \node[anchor=west, font=\small\bfseries] at (-0.2,0.95) {comm / mode};
    \draw[black!45, line width=1pt]                 (0,0.45) -- (1.2,0.45);
    \node[anchor=west, font=\footnotesize] at (1.35,0.45) {local};
    \draw[black!45, line width=1pt, densely dashed] (0,0.0)  -- (1.2,0.0);
    \node[anchor=west, font=\footnotesize] at (1.35,0.0)  {group};
    \draw[black!45, line width=0.8pt, densely dotted](0,-0.45)-- (1.2,-0.45);
    \node[anchor=west, font=\footnotesize] at (1.35,-0.45){global};
  \end{scope}
 
\end{tikzpicture}}
    \caption{Communicator hierarchy and execution modes. Each \texttt{Worker}  owns a \texttt{local\_comm}. Several \texttt{Workers} can be combined into a
\texttt{group\_comm} (here, the first two), and \texttt{global\_comm} spans
the ranks of all workers. 
In \emph{local} mode (solid arrow), each worker runs its own \texttt{Engine} instance
independently (e.g. for event searches). In \emph{group} mode
(dashed arrow), the \texttt{Workers} of a group pool their ranks to communicate with a single, larger
\texttt{Engine} instance (e.g. for global minimization). In \emph{global} mode (dotted arrow),
all workers communicate through \texttt{global\_comm}, which has no \texttt{Engine}
attached and is meant to be used for collective operations.
}
    \label{fig:three_worker_mode}
\end{figure*}

To also support these two use cases, the \texttt{Manager} relies on three levels of MPI communicators: one 'local' per worker, one 'group' spanning a subset of workers, and one 'global' spanning all workers, with the latter two used to perform synchronous operations. \texttt{pyKMC} uses one \texttt{Engine} per worker, plus one shared \texttt{Engine} with the 'group' communicator, allowing the user to choose the number of cores required for full system operation. The 'global' communicator is meant to be used to parallelize Python functions (see Fig. \ref{fig:three_worker_mode}).

A \texttt{Factory} component is used to facilitate usage. The \texttt{Manager} can execute every method of the \texttt{Engine} and every extra Python function it has been provided. An automatic mode switching is provided to switch between 'local', 'group', or 'global' calls (see usage example Fig. \ref{fig:manager_usage}).

\begin{figure}
    \centering
\begin{lstlisting}[basicstyle=\ttfamily\scriptsize]
# local mode  
future = manager.event_search(...) #non-blocking, return immediately 
## ... 
result = [f.result() for f in futures] #blocking until the job completes 

# group mode 
result = manager.group_minimization(...) #blocking 

# global mode 
result = manager.global_compute_graph(...) #blocking
\end{lstlisting}
\caption{Example use of the manager in each execution mode. In \emph{local} mode,
event searches submits jobs to the queue and immediately returns a
future. The caller can keep submitting jobs, which then run concurrently on
the available workers, and retrieves each result with \texttt{future.result()},
which blocks until that job completes. Group and global operations
(\texttt{group\_minimization}, \texttt{global\_compute\_graph}) are blocking.}
    \label{fig:manager_usage}
\end{figure}

\section{\label{section:getting_started}Getting started with pyKMC} 

\subsection{Installation}
\texttt{pyKMC} comes with online documentation, available at \url{https://hugomoison.github.io/pyKMC/}. \texttt{pyKMC} requires Python $\ge$ 3.10 and can be obtained from \url{https://github.com/hugomoison/pyKMC/}. The installation section of the documentation explains how to install \texttt{pyKMC} manually. Automatic installation scripts are also provided for Linux and macOS installing \texttt{pyKMC} together with LAMMPS, pARTn and IRA in a single step.

\subsection{Running a simulation}

While it is possible to use all different components of the program in a Python script to perform the KMC algorithm, \texttt{pyKMC} use an INI-format script file as configuration. This file contains general simulation parameters, as well as tool-specific settings needed to run the different stages of the simulation workflow (see Fig. S1 in SI). This file coupled with an extended XYZ-format initial atomic configuration and the interatomic potential description are all that is needed to start a simulation. 

In order to keep track of the simulation, multiple output files are provided. A pykmc.log (see Fig. S2 in SI) and a pykmc.out (see Fig. S3 in SI) file output the different steps of the simulation, and all accessible event information at each step is recorded in a pykmc.events file (see Fig. S4 in SI).  

During the simulation, multiple parts of the algorithm can silently fail (e.g., shape matching, event searches). While these failures are not fatal, they can be tracked in a pykmc.info file (see Fig. S5 in SI), which uses a YAML format for easy analysis, allowing the user to find potential problematic behavior and adjust simulation parameters.

\subsection{Documentation and examples}

To help new users, the online documentation includes a user guide that describes the basic parameters needed to run a simulation and additional files explaining in more detail specific implementation. A complete reference of all available parameters, along with their descriptions, is also provided. A set of examples covering point defect diffusion, vacancy and self-interstitial atom recombination and vacancies clustering. Users can directly run these examples and adapt them to their own systems.

\section{\label{section:application}Applications}

To validate \texttt{pyKMC}'s implementation, we compare the package with MD for selected applications relevant to radiation damage. These applications were deliberately chosen to involve timescales accessible to MD to allow a direct comparison. They therefore do not correspond to applications or regimes where KMC is most advantageous.

For all applications below, we follow the same procedure to generate initial configurations at specific temperatures. We first prepare an initial configuration in a cubic simulation box. Then we perform a 1 ns NPT-MD simulation at the required temperature and at zero pressure to equilibrate the system. The final configuration is used as input to both the NVT-MD and off-lattice atomic KMC simulation. This ensures that the density is set to correspond to the right temperature, even when moving from local minimum to local minimum using the KMC algorithm.

\subsection{\label{subsection:point_defect_diffusion}Point defect diffusion}

We first compare \texttt{pyKMC} with MD on single point defect systems:  one vacancy in a 2047-atom fcc copper system ($V_{Cu}$) and one SIA in a 2049-atom fcc copper system ($I_{Cu}$) described by the Mishin EAM potential~\cite{mishin2001}, and one vacancy in a 1999-atom bcc iron system ($V_{Fe}$) with the Becquart-Veiga potential~\cite{veiga2013}. 

We start with a few aKMC steps to extract relevant energy barriers (see Fig. \ref{fig:pdd_energy_barrier}) at temperatures varying from 300 to 1200~K for copper and 300 to 1100~K for iron. 

For the $V_{Cu}$ system, \texttt{pyKMC} identifies two mechanisms around the vacancy corresponding to the first-neighbor vacancy jump, with an energy barrier of about 0.7~eV, and the second-neighbor vacancy jump, with an energy barrier of about 4.5eV.

The $I_{Cu}$ system shows three types of barriers, ranging from approximatively 0.09eV to 3.8 eV, with the two lowest energy mechanisms corresponding to rotation-translation and pure rotation events with an energy barrier of about 0.20eV. The highest energy barrier corresponding to SIA neighbor rearrangement. 

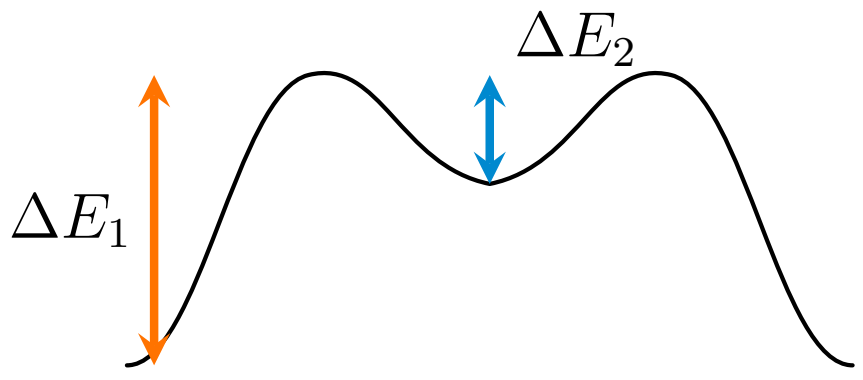
\begin{figure}
    \centering
    \begin{tikzpicture}[scale=0.6]
\draw[thick, line cap=round, line join=round]
  (-4.0, -1.8)
  .. controls (-3.2, -1.8) and (-2.8,  1.2) .. (-2.0, 1.4)
  .. controls (-1.2,  1.6) and (-1.0,  0.4) .. ( 0.0, 0.2)
  .. controls ( 1.0,  0.4) and ( 1.2,  1.6) .. ( 2.0, 1.4)
  .. controls ( 2.8,  1.2) and ( 3.2, -1.8) .. ( 4.0, -1.8);
\draw[orange!90!red, ultra thick, <->, >=stealth]
  (-3.7, -1.8) -- (-3.7, 1.4);
\node[black, left] at (-3.7, -0.2) {$\Delta E_1$};
\draw[cyan!70!blue, ultra thick, <->, >=stealth]
  (0.0, 0.2) -- (0.0, 1.4);
\node[black, right] at (0.03, 1.8) {$\Delta E_2$};
\end{tikzpicture}
    \caption{Schematic representation of the PES for one vacancy jump in iron. The potential presents a metastable state, and the jump occurs in two steps.}
    \label{fig:pdd_metastable_iron}
\end{figure}

\begin{figure}
    \centering
    \begin{overpic}[scale=0.7]{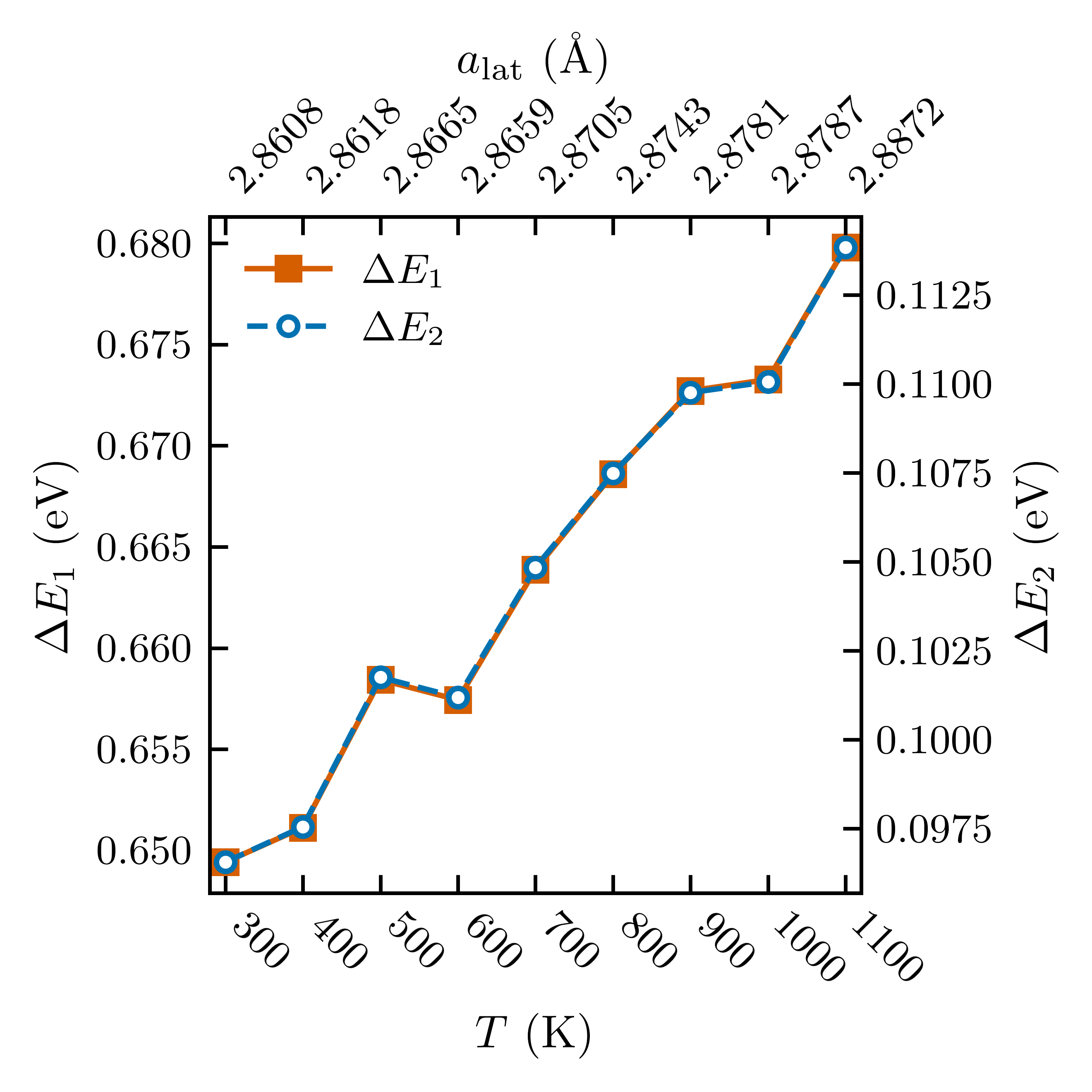}
        \put(2,98){a) Fe - 1 Vacancy}
    \end{overpic}
    \begin{overpic}[scale=0.7]{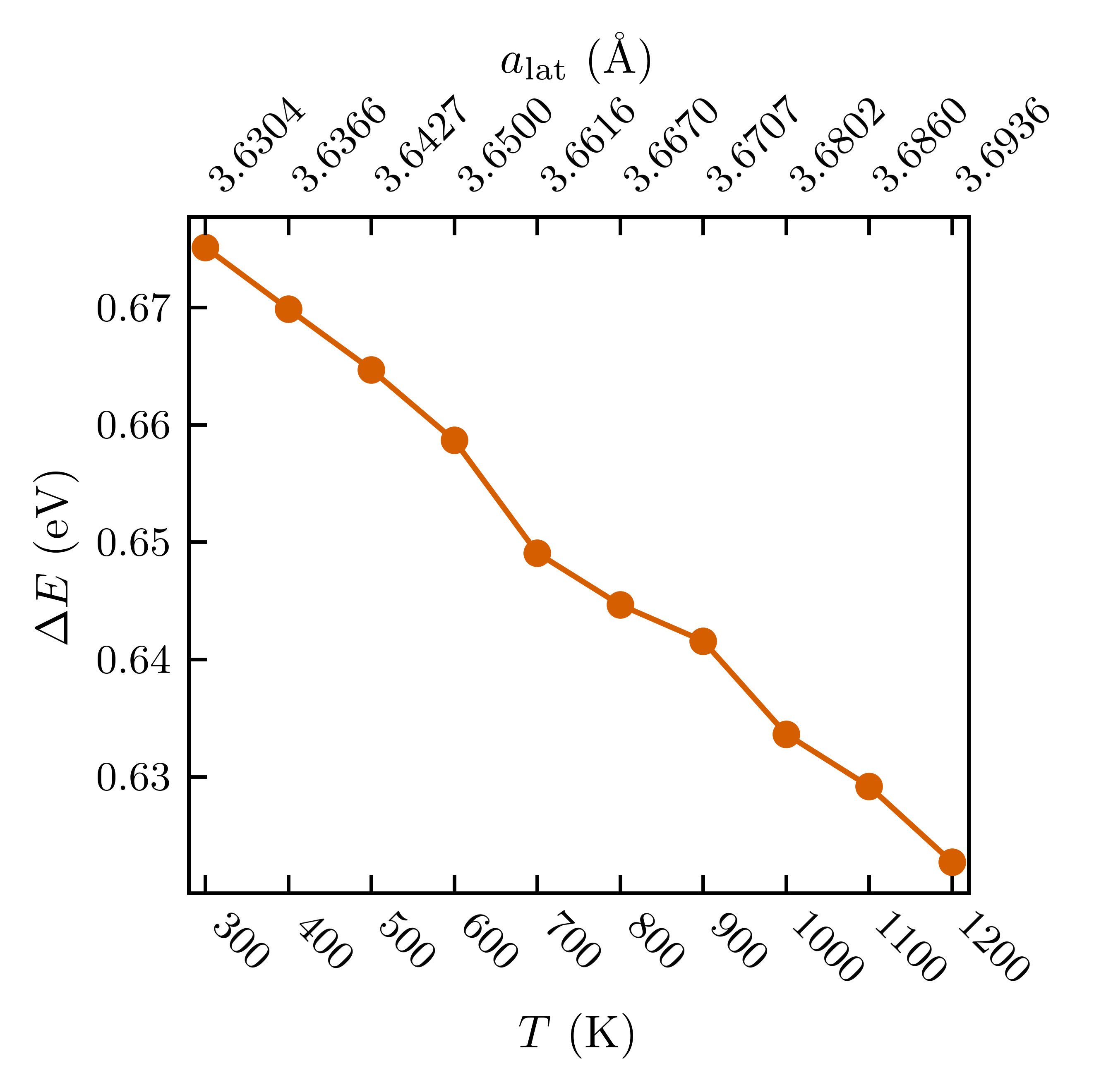}
        \put(2,98){b) Cu - 1 Vacancy}
    \end{overpic}
    \begin{overpic}[scale=0.7]{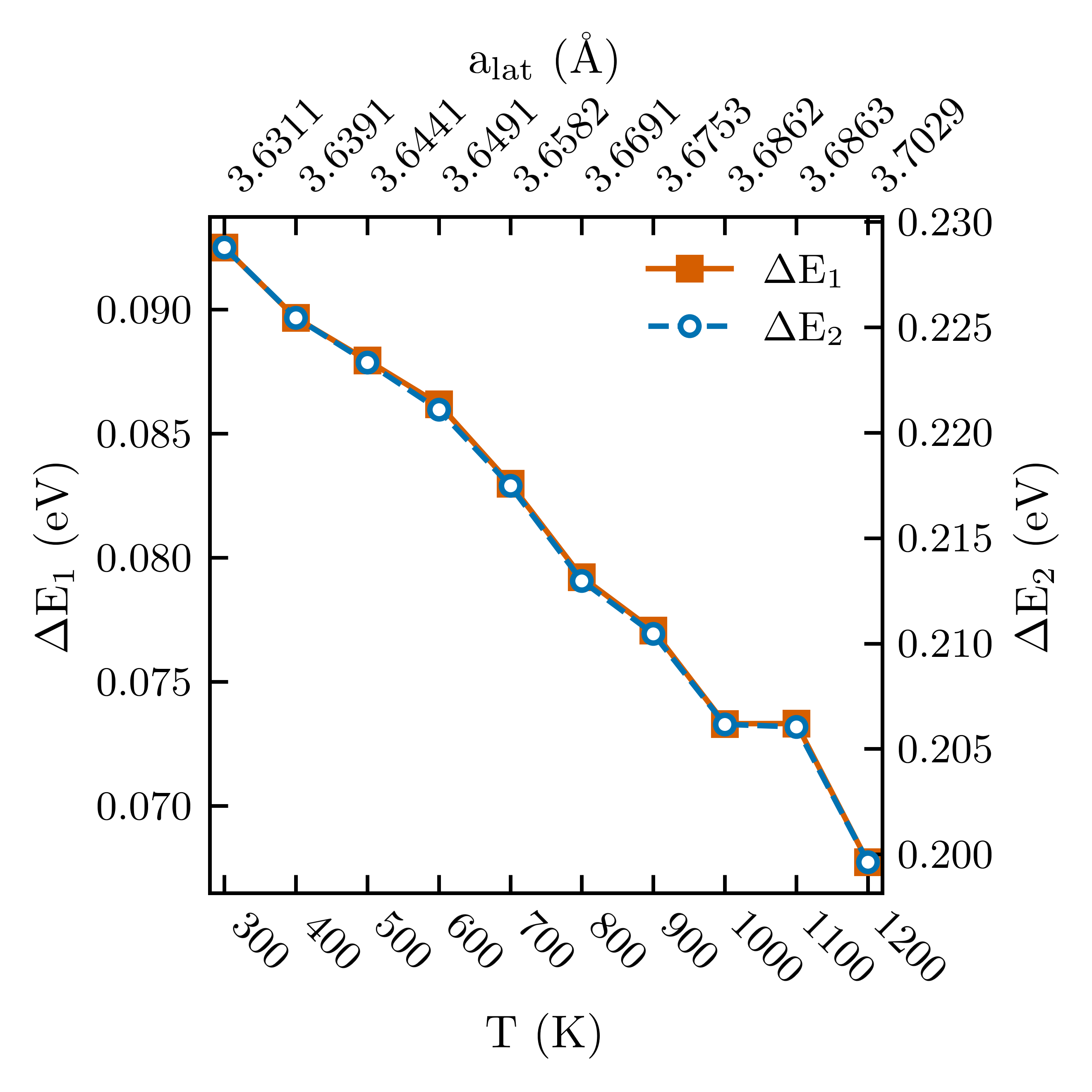}
        \put(2,98){c) Cu - 1 SIA}
    \end{overpic}
    \caption{Relevant energy barriers $\Delta E$ as a function of the temperature $T$ and lattice parameter $a_{lat}$. a) Shows the energy barriers of the vacancy jump for the iron system, which occurs in two steps (see Fig. \ref{fig:pdd_metastable_iron}). b) Shows the energy barrier of the vacancy jump in copper and c) the SIA rotation-translation energy barrier $\Delta E_1$ and pure rotation $\Delta E_2$ energy barrier.}
    \label{fig:pdd_energy_barrier}
\end{figure}

For the $V_{Fe}$, \texttt{pyKMC} finds three mechanisms from the ground state, one of about 0.64 eV corresponding to the vacancy jump ending in a shallow metastable state that splits the vacancy diffusion mechanisms into two steps, as shown in Fig. \ref{fig:pdd_metastable_iron}, consistent with previous kART studies~\cite{brommer2014, rahman_ironkart}, and two of about 2.6eV and 3.1eV corresponding to vacancy jumps involving second and third neighbor atoms.

Because of the energy spread between the lowest and second-lowest energy mechanisms in these three systems, the relatively short simulations performed here only select the lowest energy pathway and the discussion that follows focuses on these only.

The first NPT-MD equilibration leads to increased simulation box volume with increasing temperature, affecting the diffusion energy barriers. The energy barrier of the jump increases for $V_{Fe}$  while it decreases for $V_{Cu}$, indicating that the vacancy is stabilized with increasing volume in bcc configurations unlike fcc's. For the range of temperatures studied, the variation between the energy barriers at the lowest and the highest temperature is of the order of 0.03 to 0.05~eV. For $I_{Cu}$ the variation in energy barriers is slightly smaller, with values ranging from 0.093~eV and 0.23~eV at 300K to 0.068~eV and 0.20~eV at 1200~K for the rotation-translation and the pure rotation events, respectively.

Given the relatively small thermal correction, to a first approximation, energy barriers can be considered constant in a constrained range of temperatures. This allows us to select temperature ranges where a direct comparison with MD is possible, with the caveat that at sufficiently high temperatures to accumulate diffusion data with MD, the time between jumps is significantly reduced, increasing self-correlated jumps that are ill-described by the standard transition state theory that forms the theoretical basis for KMC. 

We performed ten 100~ns MD  and ten 5000-steps \texttt{pyKMC} runs at temperatures varying from 700K to 1100K for the $V_{Fe}$, from 900K to 1200K for $V_{Cu}$, and from 300K to 600K for the $I_{Cu}$ systems. 

\begin{figure}
    \centering
    \begin{overpic}[scale=0.7]{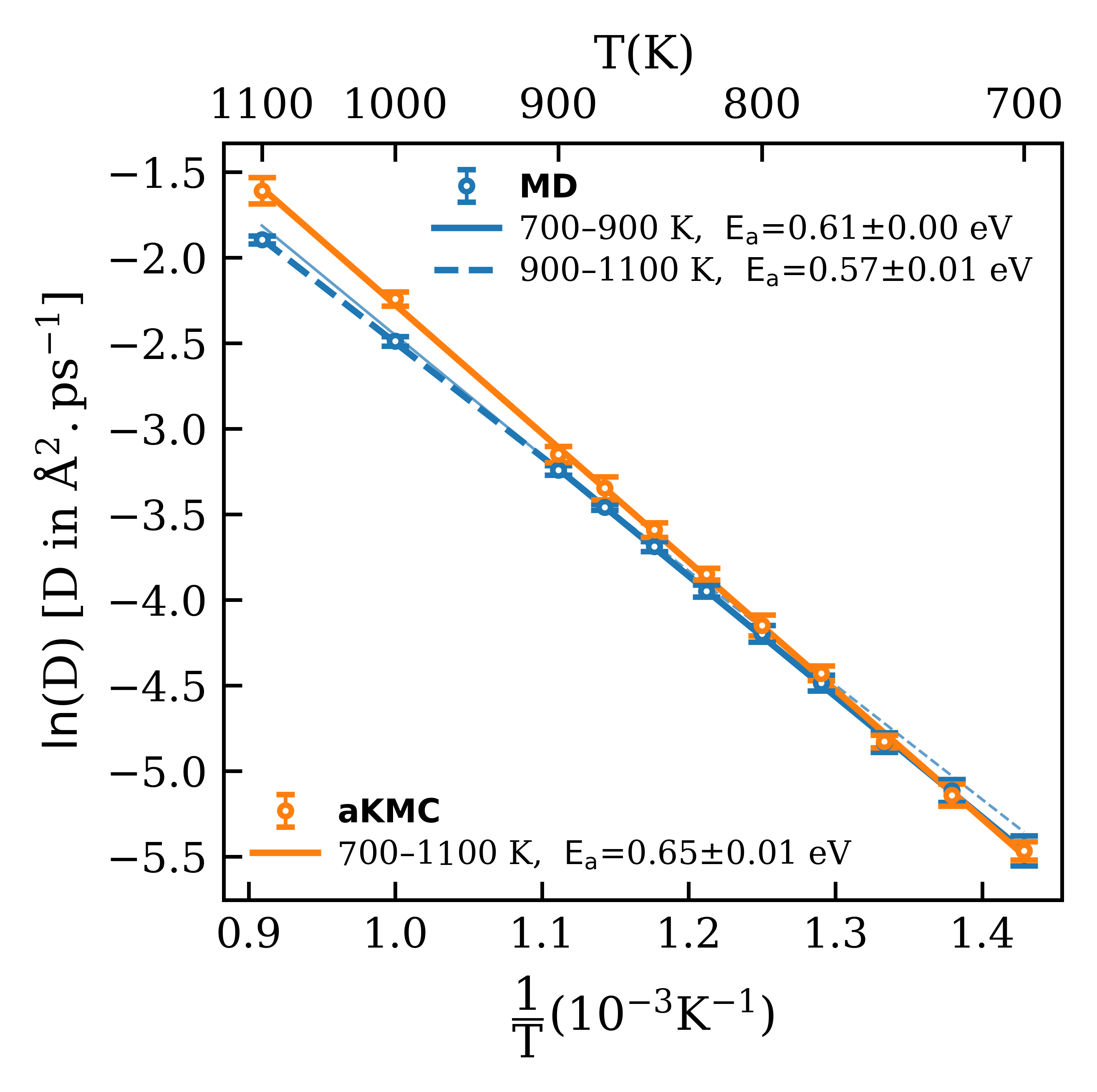}
        \put(2,98){a) Fe - 1 Vacancy}
    \end{overpic}
    \begin{overpic}[scale=0.7]{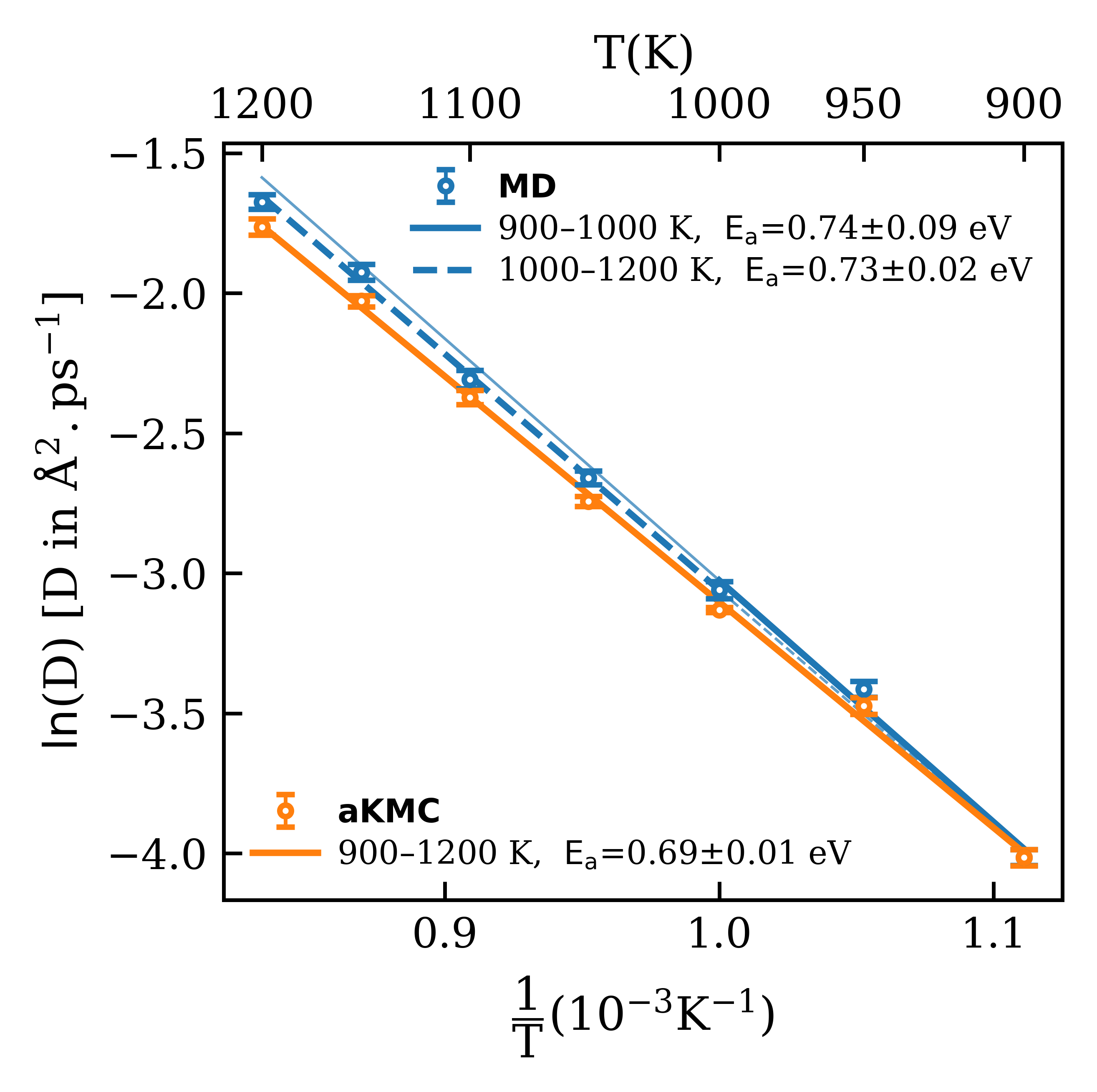}
        \put(2,98){b) Cu - 1 Vacancy}
    \end{overpic}
    \begin{overpic}[scale=0.7]{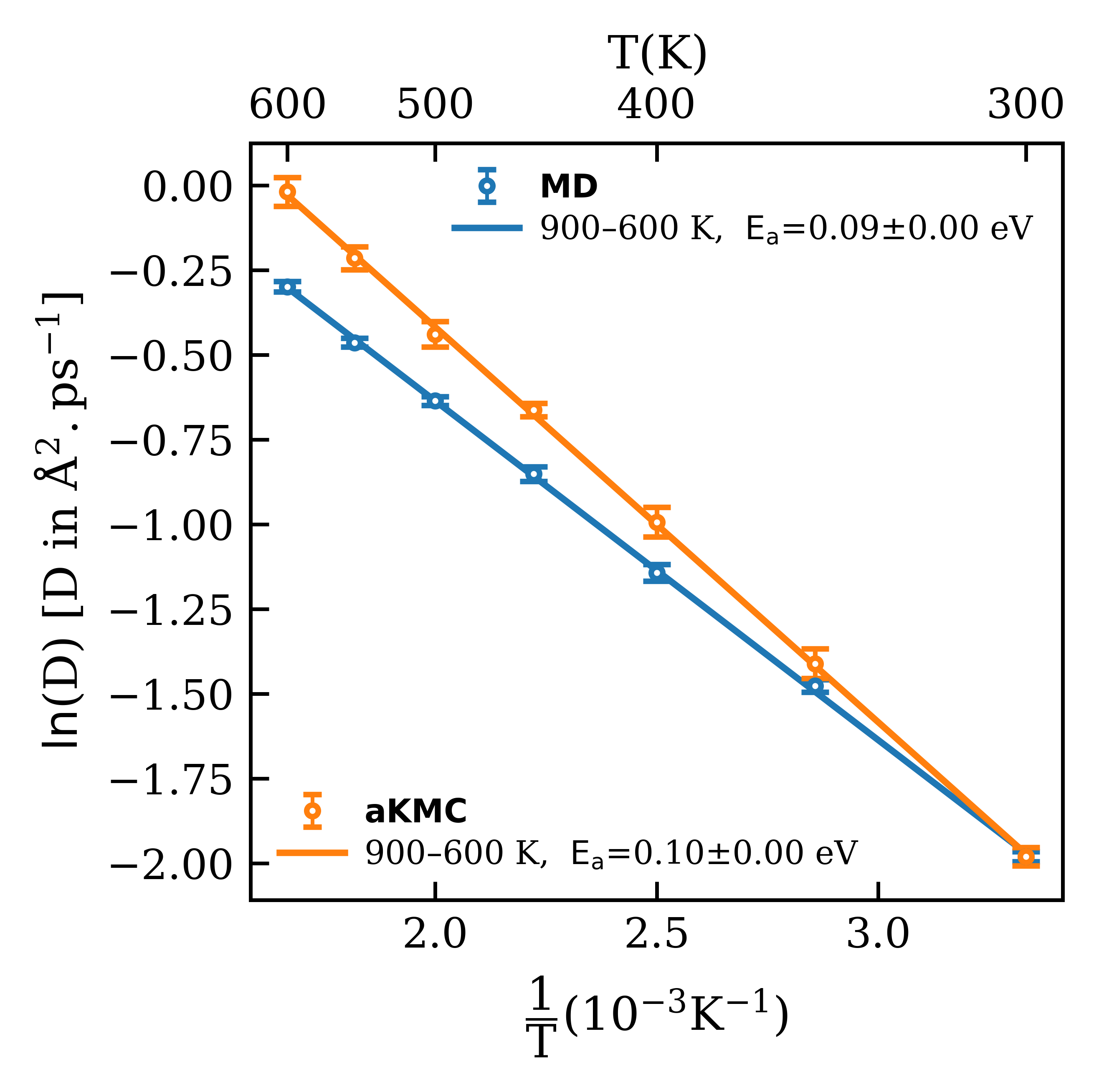}
        \put(2,98){c) Cu - 1 SIA}
    \end{overpic}
    \caption{Evolution of the diffusion coefficient as a function of the inverse temperature. a) Shows iron system with one vacancy values, b) values for the copper system with one vacancy and c) with one SIA. Lines represent an Arrhenius fit, $Aexp(-E_a/k_B T)$. For a) and b), two fits were performed for MD values, one for lower temperatures (plain line) and one for higher ones (dotted lines).  }
    \label{fig:pdd_arrhenius}
\end{figure}

The diffusion coefficients, $D$, are calculated from the square displacement, $SD$ : $D = SD(t)/6t$, where $t$ is the simulation time. The attempt frequency coefficient $k_{0}$ (see eq. \ref{eq:rate}) was adjusted so that the mean diffusion coefficients of MD and pyKMC match at the lowest temperature, resulting in a value of $8.33 \times 10^{13}$~s$^{-1}$, for $V_{Fe}$, $6.6 \times 10^{-12}$~s$^{-1}$ for $V_{Cu}$ and $1.3\times 10^{-12}$~s$^{-1}$ for $I_{Cu}$. The mean diffusion coefficient values at each temperature are shown in Fig. \ref{fig:pdd_arrhenius} and have been adjusted with an Arrhenius law $D=Aexp(-E_a/k_BT)$ where $E_a$ is the activation energy.

For $V_{Fe}$ and $V_{Cu}$, MD exhibits non-linear effects that can be observed with two Arrhenius law adjustments, one for the lower temperatures and one for the highest. For the iron system, this gives an activation energy of 0.61~eV for $ T \in [700,900]$~K, and of 0.57~eV for $ T \in [900,1100]$~K . For the copper system, the variation is less pronounced with an activation energy of 0.74~eV $ T \in [900,1000]$~K barely dropping to 0.73~eV for $ T \in [100,1200]$~K. Over these temperature ranges, \texttt{pyKMC} values are well adjusted with one Arrhenius fit with an activation energy of 0.65~eV for the iron system and 0.69~eV for the copper system. Not surprizingly, MD and aKMC results are in excellent agreement at low temperatures, where the transition state theory holds best. A slight divergence can be seen at higher temperatures, close to the fusion point, where correlations and anharmonic effects become important. 

For the diffusion of the SIA in copper, MD results present an activation energy of 0.09~eV, and aKMC, a value of 0.10~eV. The slight difference can be attributed to the small value of the energy barrier, making the assumption of uncorrelated transition events a limiting case. Overall, aKMC results are in good agreement with MD and successfully reproduce its results.

\subsection{\label{subsection:Fe_vacancies_clusters}Fe vacancies clusters} 

\begin{figure}
    \centering
    \begin{overpic}[scale=0.2]{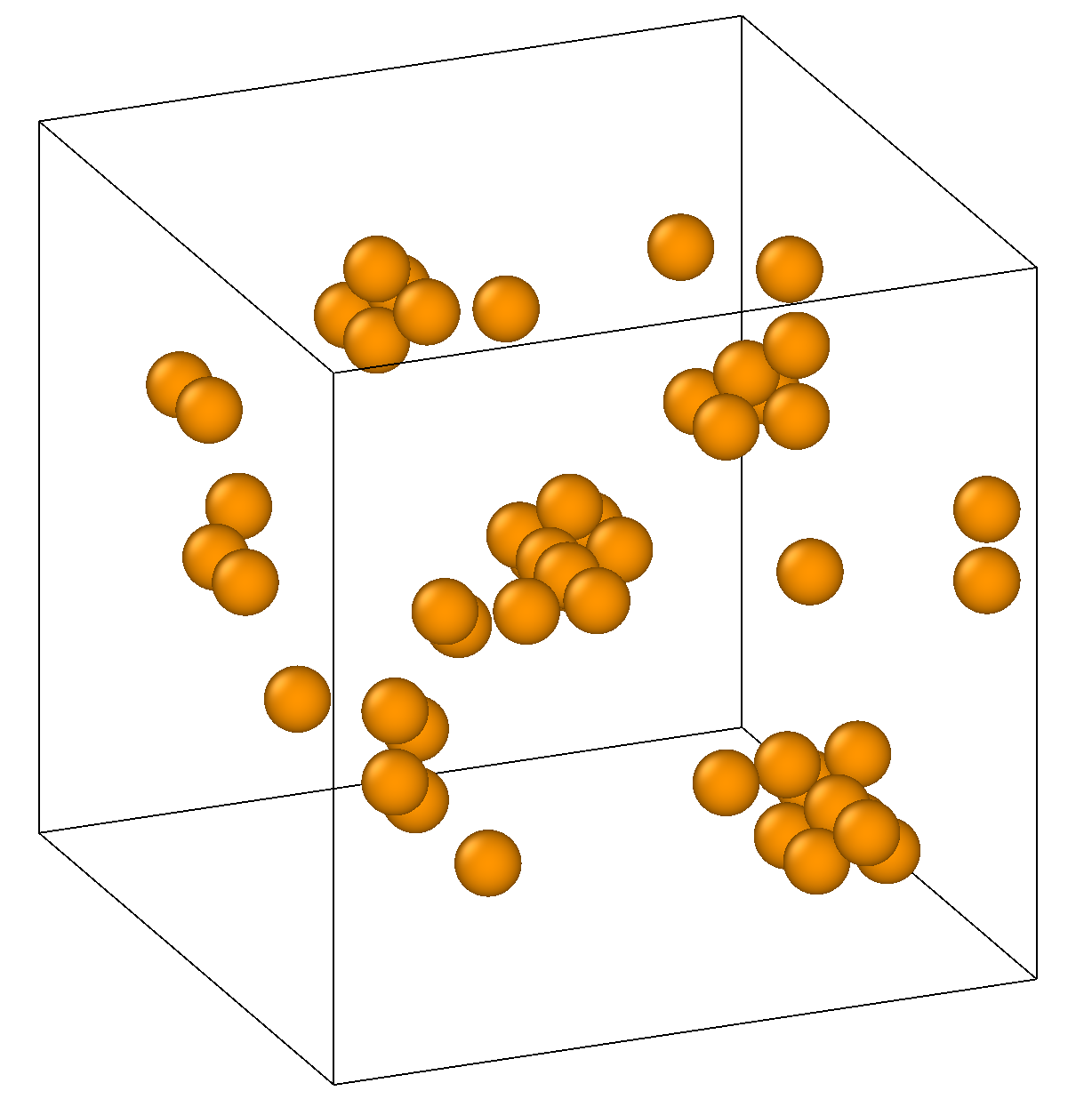}
        \put(2,98){a)}
    \end{overpic}
    \begin{overpic}[scale=0.2]{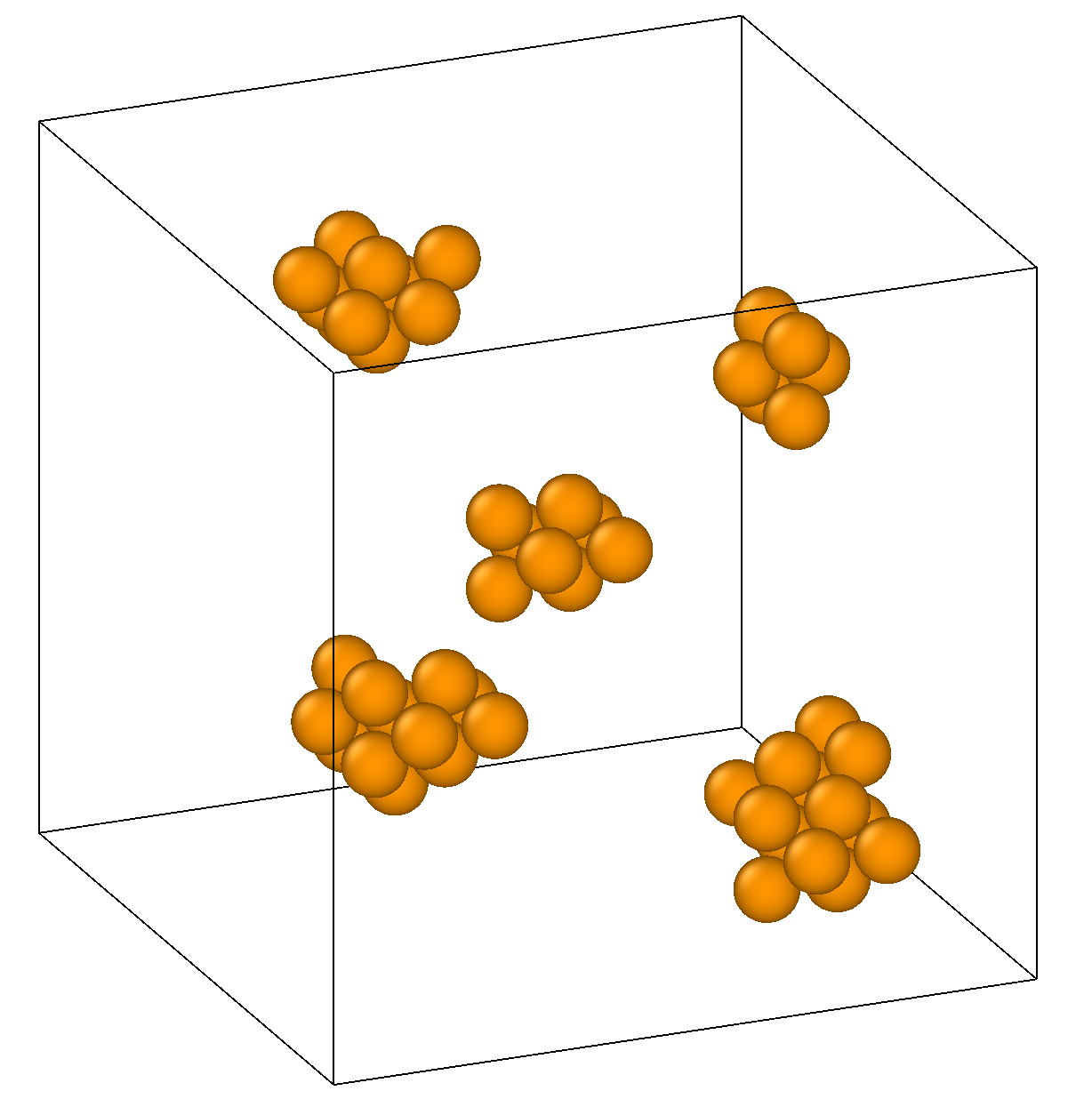}
        \put(2,98){b)}
    \end{overpic}
    \caption{Iron systems with 50 vacancies. Each sphere represents one vacancy determined using the Wigner-Seitz defect analysis in OVITO\cite{stukowski2010visualization} Figure a) represents the configuration at the start of an aKMC simulation and figure b) represents one configuration at the end of an aKMC simulation after vacancy clustering is observed.}
    \label{fig:fe50vac_system_evolution}
\end{figure}

We present the evolution of 50 vacancies in a bcc iron system of 1950 atoms at 600K with the Becquart-Veiga potential~\cite{veiga2013}, as a standard system for evaluating accelerated methods~\cite{brommer2014,beland2015}. Vacancies are initially distributed randomly throughout the system and their aggregation follows. A short MD-NPT relaxation leads to a supercell of 28.61\r{A}. Five 1~ms NVT-MD with the same initial configuration but different initial velocities are compared to aKMC. For the aKMC, we use an attempt frequency coefficient of $8.33\time 10^{13}$~s$^{-1}$ identical to the one determined in the previous section. After a few thousands steps, corresponding to approximately 0.1ms, consistent with previous kART study~\cite{brommer2014}, vacancies diffuse with the same mechanisms observed in the previous section. Vacancy clusters form and no new atomic environments are encountered. The system is then in a state where flickering appears, when one atom forming a cluster moves to its second neighbors with the reverse mechanism having an energy barrier of the order of 0.05-0.10eV. 
The first-time passage basin algorithm, with an energy threshold of 0.8~eV, is activated after flickering is observed in order to obtain a simulation time of tens of microseconds (see Fig. \ref{fig:fe50vac_system_evolution}).  

\begin{figure}
    \centering
    \includegraphics[scale=0.7]{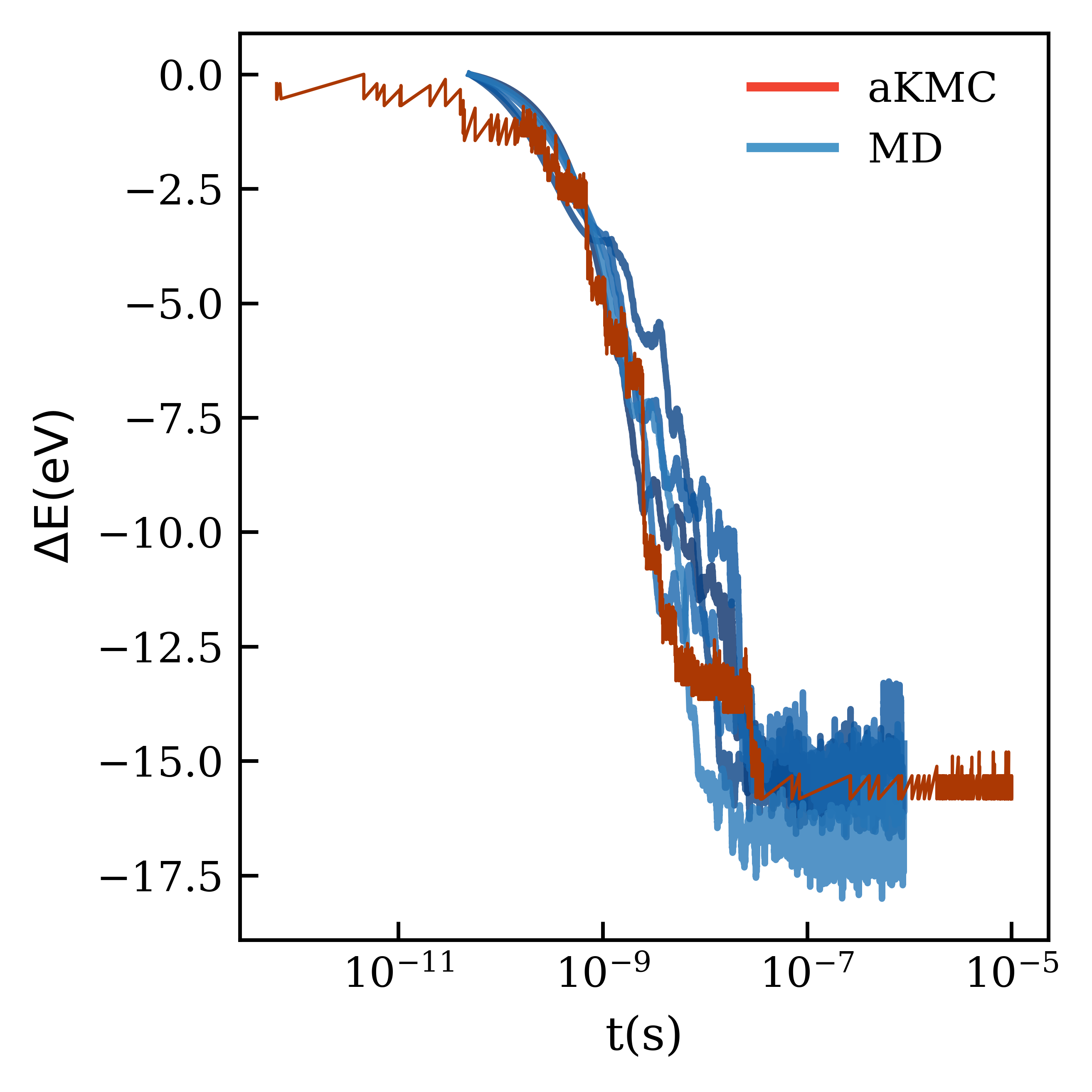}
    \caption{Total energy variation as a function of time (in log scale) for MD (in blue) and aKMC (in red) simulations for 50 vacancies in bcc iron at 600~K. The decrease in energy represents vacancies clustering. For MD, the energy values have been smoothed in order to remove noise using Savitzky-Golay filter~\cite{savitsky_1964} implemented in Scipy~\cite{virtanen2020scipy}.}
    \label{fig:fe_clusters_energies}
\end{figure}

Fig. \ref{fig:fe_clusters_energies} shows how the total energies evolve as a function of the simulation time. We observed vacancy clustering timescale agreement between MD and aKMC.

\subsection{\label{subsection:si_annealing}Si annealing}

\begin{figure}[!h]
    \centering
    \includegraphics[scale=0.3]{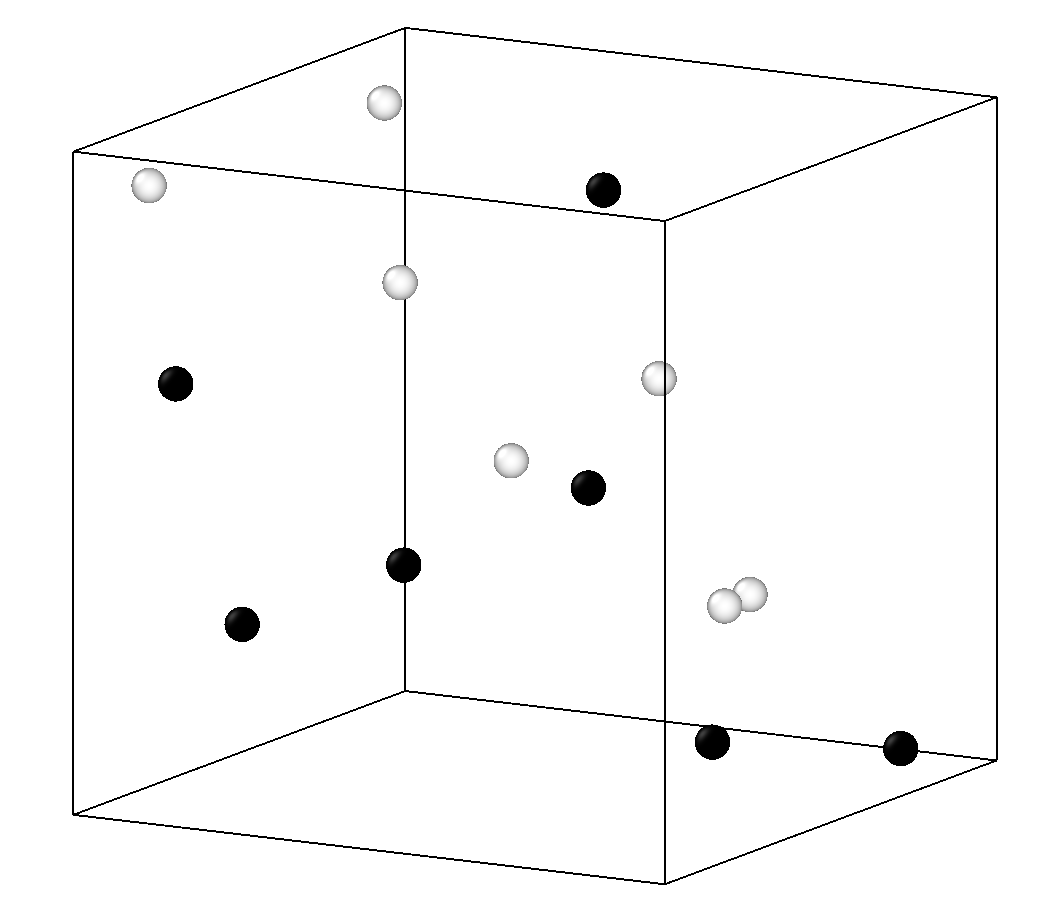}
    \caption{Initial configuration obtained after 1ns of MD-NPT equilibration. Black spheres correspond to vacancies and white ones SIAs, determined using the Wigner-Seits defect analysis implemented in OVITO~\cite{stukowski2010visualization}.}
    \label{fig:Si_initial_config}
\end{figure}

Finally, we present the evolution of a 8000-atom c-Si system with 14 randomly positioned point defects ---7 vacancies and 7 SIA--- (see Fig. \ref{fig:Si_initial_config}), at 500~K in a 54.40~\r{A} supercell after the MD-NPT relaxation. We ran four MD-NVT simulations of 1~ms and compared them with aKMC simulations with an attempt frequency of 15$\times 10^{13}s^{-1}$. During the simulations, vacancies and SIA progressively recombine through mostly vacancy diffusion, with energy barrier of about 0.5eV, while SIA diffusion correspond to energy barrier of about 0.9eV, as observed in~\cite{beland2011}, with a stepwise decrease in energy happening less frequently as the defect density is reduced. 

\begin{figure}[h!]
    \centering
    \includegraphics[scale=0.7]{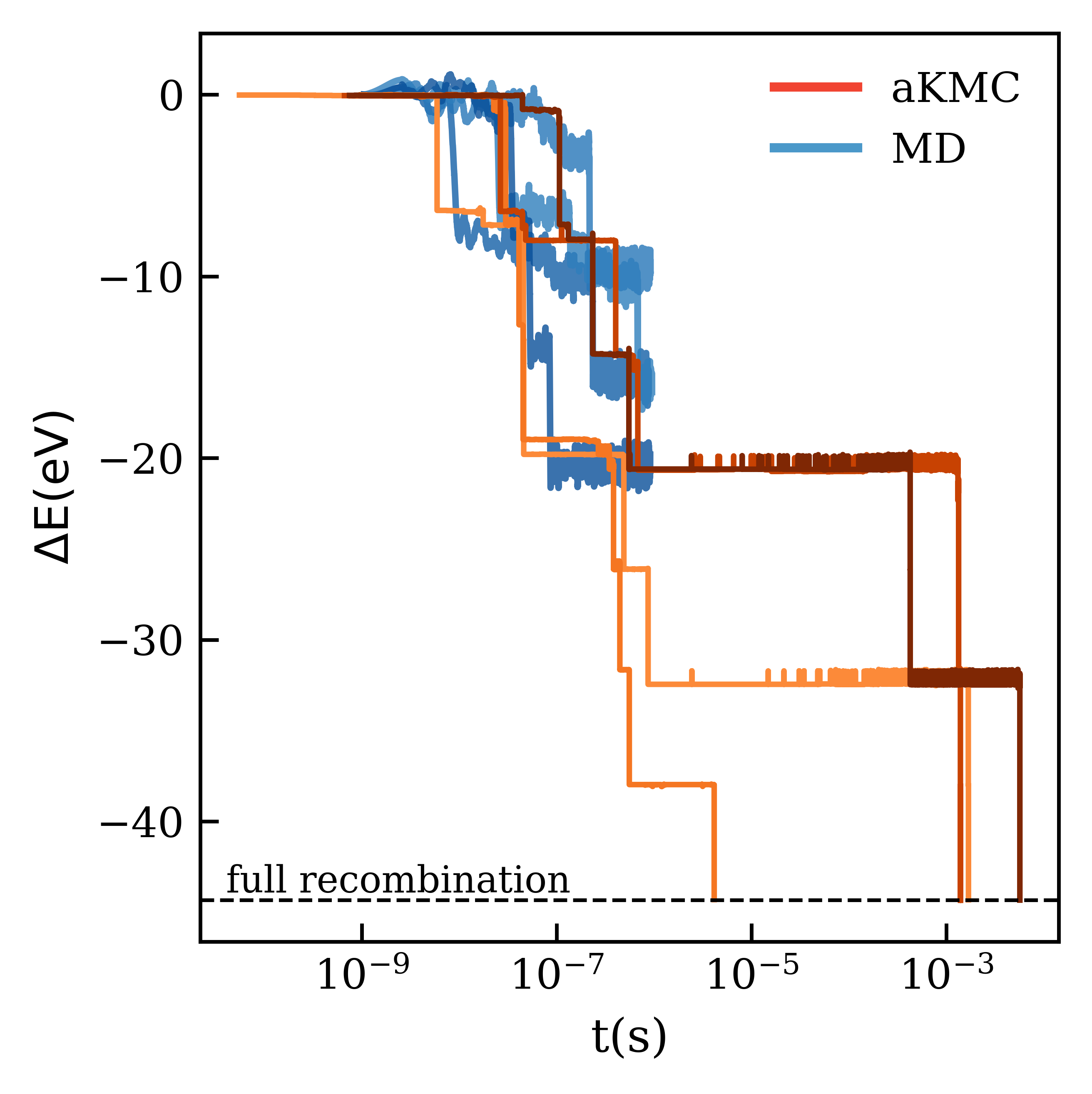}
    \caption{Energy variation as a function of time (on log scale) for MD and aKMC simulations. MD values have been smoothed using Savitsky-Golay filters~\cite{savitsky_1964} implemented in Scipy~\cite{virtanen2020scipy} to remove noise. Each downward step in energy corresponds to a vacancy-SIA annihilation. In aKMC simulations, full vacancy-SIA recombination is reached, represented by the dashed black line.}
    \label{fig:si_energies_plot}
\end{figure}

Figure~\ref{fig:si_energies_plot} shows the energy variation during the simulations. Typically, after 1~ms, 4-5 vacancy-SIA recombinations are observed, for MD and aKMC, showing strong consistency between the two approaches, with full recombination achieved after 2792, 7665, 17371, and 20223 steps corresponding to 4.1$\times 10^{-6}$s, 1.7$\times 10^{-3}$s, 5.7$\times 10^{-3}$s and 1.4$\times 10^{-3}$s respectively. 

To reach these timescales, aKMC simulations took between 18~h and 101~h on 16 cpus, corresponding to 288~hcpu and 1616~hcpu while the 1~ms MD took 150~h on 16 cpus corresponding to 2400~hcpu.

\subsection{\label{section:comparison} Comparison with the kinetic ART}

As \texttt{pyKMC} builds on many elements of kART~\cite{el-mellouhi2008,beland2011}, with a global rewrite of the basic code, it is useful to compare their relative computational cost. 
For that purpose, we performed two 20 aKMC steps for a system of 4000 Ni atoms, with one vacancy and one SIA using the Bonny 2013 potential~\cite{bonnyInteratomicPotentialStudying2013}, on eight cores, to ensure a reasonable balance between the generation of the catalog for new events and the reuse of previously identified topologies. 

We find that \texttt{pyKMC} ran 39 times faster than kART. This increase in performance can be attributed to multiple factors. First, the tools used, i.e., the direct implementation of the ARTn algorithm in LAMMPS, and the usage of IRA. Furthermore, in \texttt{pyKMC}, contrary to kART, symmetric events are determined using SOFI from a single generic event, while kART treats those events as independent, increasing the number of event searches needed to find them all. In other words, if four events are symmetrical and one of them is found in \texttt{pyKMC}, we automatically have access to the three other events, while kART needs to pursue event searches.

In addition to these computational gains, \texttt{pyKMC} shows a dramatically reduced number of failed reconstructions when moving from generic to specific events with IRA, and a higher success rate for event searches, using the latest version of the ARTn plugin, improving also on the stability of the generated trajectories.  

\section{\label{section:roadmap_and_limitation}Roadmap and limitations}

\texttt{pyKMC} is in active development, where current focus can be categorized into two parts, improving the code in order to achieve better performance and improving the algorithm to efficiently study more complex systems.

Some additional features are already present in the repository and are being tested. This includes 
\begin{itemize}
    \item a recycling mechanism in order to reuse specific events, from previous steps centered on atoms far away from the atoms that moved significantly the last step;
    \item a bias mechanism in order to force the selection of unlikely events based on direction (e.g. to a surface) or to target a specific atomic environment;
    \item the calculation of the attempt rate using harmonic approximation;
    \item a dynamic determination of the active volume.
    \item Dimer and Dynamic Active Volume Dimer \cite{liang2023saddle} saddle search engines
    \item Saddle searches accelerated by Gaussian Process Regression \cite{goswami2025efficient,goswami2026adaptive}
    
\end{itemize}

Alloys can be quite challenging to simulate since accounting for atom types during atomic environment classification results in many different environments, thus many event searches. Current developments focus on reconstructing events using only the geometry of the environments, or considering the atom types of only a few atoms that significantly move during an event, increasing the proportion of the catalogued events. 

Achieving long time scale simulations for large systems with a large number of defects can still be, with every possible effort, challenging. While off-lattice KMC is necessary to properly describe all possible events, on-lattice KMC has shown in the past the ability to simulate simple defects with low elastic distortion and is much more efficient. Ongoing development is done in order to first, determine atomic environments where all events can safely be approximated on-lattice  from the generic event catalog, and then determine on-lattice and off-lattice regions, with the goal of moving to a fully  hybrid off-lattice/object KMC simulation~\cite{candela2021}. 

On-the-fly machine learning potential training is being implemented, using atomic configurations obtained during event searches, following previous kART work~\cite{sanscartier2023}.

\section{\label{section:conclusion}Conclusion}

The study of the long-time evolution of systems, at the atomic scale, is challenging but essential to understand mechanisms arising on relevant experimental time scales. While methods such as off-lattice kinetic Monte Carlo ones have been available for a few decades, ~\cite{henkelman2001, el-mellouhi2008, kara2009,xu2011a,beland2011}, the development of machine-learned interatomic potential close in precision to DFT calculations is rekindling the interest for solid and versatile algorithms and packages able to address a broad spectrum of systems.  
With a modern object-based structure that incorporates state-of-the-art methods such as ARTn~\cite{poberznik2024}, IRA~\cite{Gunde_IRA2021,GUNDE2022100264}, SOFI~\cite{Gunde_2024_sofi} and NAUTY~\cite{mckayPracticalGraphIsomorphism2014}, \texttt{pyKMC} aims to provide the basic tools to 
tackle these challenges and facilitate future algorithm developments. 
 
As shown in this paper, \texttt{pyKMC} reproduces MD results on systems relevant to the study of radiation damage, while offering the capacity to go much beyond MD timescales and capturing the full richness of activated kinetics. It is currently being applied for more complex problems, including  post-cascade aging, Frenkel pair recombination, SIA-cluster diffusion and much more.

\section*{Source code availability} 

pyKMC is released under the MIT license. The source code is available at
\url{https://github.com/hugomoison/pyKMC}. The version described in this
work is tagged \texttt{v1.0.0}. Documentation, including installation
instructions and examples, is available at
\url{https://hugomoison.github.io/pyKMC/1.0.0/}.

\section*{Acknowledgements}
We acknowledge the support of the Natural Sciences and Engineering Research Council of Canada (NSERC), Natural Resources Canada and the Canadian Nuclear Laboratories Limited. We thank Calcul Québec and the Digital Research Alliance of Canada for generous allocation of computer resources.

\section*{Declaration of interests}

The authors declare that they have no known competing financial interests or personal relationships that could have appeared to influence the work reported in this article.

\bibliographystyle{elsarticle-num}
\bibliography{references}

\clearpage
\section*{Supplementary Material}
\section*{pyKMC usage example} 
We present input and expected outputs for an aKMC simulation of a system composed of one
vacancy in a 2047-atoms fcc copper system. This example is available at \url{https://github.com/hugomoison/pyKMC/tree/develop/examples/Cu_fcc_2047at_monovacancy}. The simulation is launched with MPI. Assuming the INI-format input file is
named \texttt{input.in}, the command is:
\begin{lstlisting}[language=bash, numbers=none]
mpirun -n 8 python -m pykmc -in input.in
\end{lstlisting} 
The code produces four output files: \texttt{pykmc.log} (see Fig. \ref{fig:log_example}), \texttt{pykmc.out} (see \ref{fig:output_example}), \texttt{pykmc.events} (see Fig. \ref{fig:events_example}) and \texttt{pykmc.info} (see Fig. \ref{fig:info_example}). In addition, a \texttt{reference\_table.pickle} file and a \texttt{visited\_environments.pickle} file store, respectively, the list of generic events discovered and the atomic environments explored during the simulation.

\begin{figure}[htbp]
\centering
\begin{minipage}{0.6\linewidth}
\begin{lstlisting}[style=ini]
[Control] 
initial_config = ./initial_config.xyz
n_steps = 100
engine = lammps
verbosity = 1
n_sessions = 7
seed = 12345

[Lammps] 
pair_style = eam/alloy 
pair_coeff = * * ./Cu01.eam.alloy Cu
min_style = cg 
minimize = 1e-10 1e-12 10000 10000

[AtomicEnvironment] 
style = cna/graph
rnei = 2.9
rcut = 6.5

[EventSearch] 
style = partn
nsearch = 10

[pARTn] 

[RateConstant] 
style = constant
k0 = 10.0
T = 300.0

[PSR] 
style = ira 
matching_score_thr = 0.4

[IRA]
kmax_factor = 2.0
\end{lstlisting}
\end{minipage}
\caption{Example of a pyKMC input file. The \texttt{[Control]} section defines the
basic simulation parameters and the number of independent LAMMPS instances. The
\texttt{[Lammps]} section specifies the interatomic potential settings passed to LAMMPS. The \texttt{[AtomicEnvironment]} section sets the style
used to describe local atomic environments (here, the Common Neighbors Analysis, CNA, as a filter and a graph as
a hasher), \texttt{rnei} is the first-neighbor cutoff distance and \texttt{rcut}
the radius of the sphere defining an atomic environment. The \texttt{[EventSearch]}
and \texttt{[pARTn]} sections control the event search, such as the number of
searches per atomic environment. Any pARTn parameter can be overridden from its
default value. The \texttt{[RateConstant]} section defines how rate constants are
computed from energy barriers. Finally, the \texttt{[PSR]} and \texttt{[IRA]}
sections set the parameters used for structure matching.}
\label{fig:input_example}
\end{figure}

\begin{figure}[htbp]
\centering
\begin{minipage}[t]{0.48\linewidth}
\begin{lstlisting}[style=term]
          |              
,---.,   .|__/ ,-.-.,---.
|   ||   ||  \ | | ||    
|---'`---|`   `` ' '`---'
|    `---              


pyKMC version : 1.0.0
Git branch    : release/1.0.0
Git commit    : v1.0.0-rc1
MPI ranks     : 8

========================================
         SIMULATION PARAMETERS          
========================================
control
    initial_config    : ./initial_config.xyz
    trajectory_output : ./trajkmc.xyz
    ...
atomicenvironment
    style             : cna/graph
    rnei              : 2.9
    rcut              : 6.5
    ...
eventsearch
    style             : partn
    nsearch           : 10
    ...
psr
    style             : ira
    ... 
...
\end{lstlisting}
\end{minipage}\hfill
\begin{minipage}[t]{0.48\linewidth}
\begin{lstlisting}[style=term]
:=> Reading initial configuration file : ./initial_config.xyz
:=> Constructing Neighbors Lists
:=> Computing Atomic Environments
:=> Generate a empty reference table

===========================
= Starting KMC simulation =
===========================
:=> Minimizing the system
:=> Random seed = 12345
Step : 1
	 :=> 1 new atomic environments found
	 :=> Searching 10 reference events
	 :=> Adding 1 events to the reference table
	 :=> Refining 12 events
	 :=> 12 active events after removing duplicates.
	 :=> Event Reconstruction
Step : 2
...
Step : 100
	 :=> 0 new atomic environments found
	 :=> Searching 0 reference events
	 :=> Adding 0 events to the reference table
	 :=> Refining 12 events
	 :=> 12 active events after removing duplicates.
	 :=> Event Reconstruction
:=> End of simulation
\end{lstlisting}
\end{minipage}
\caption{Example of the pyKMC standard output for the input file of
Fig.~\ref{fig:input_example}. Left: header listing all simulation parameters,
including default values not set in the input file (truncated). Right:
progress of the simulation, showing for each KMC step the number of new
atomic environments, event searches, events added to the reference table
and refined events.}
\label{fig:log_example}
\end{figure}

\begin{figure}[htbp]
\centering
\begin{lstlisting}[style=term, breaklines=false,
                   basicstyle=\ttfamily\fontsize{5.5}{6.5}\selectfont]
# Simulation Progress Tracking File

# Column Details:
#   Step        : Simulation step number.
#   dT(s)       : Time elapsed for this specific step.
#   T(s)        : Total time since simulation start.
#   E(eV)       : Energy of the system.
#   Ea(eV)      : Activation energy barrier of the selected event.
#   Ref         : Index in the reference table of the selected event.
#   k_evt(ps-1) : Rate constant of the selected event.
#   k_tot(ps-1) : Total rate constant of all possible events at this step.
#   drmax(A)    : Maximum atomic displacement since the previous step.
#   drtot(A)    : Sum of displacements of atoms displaced by more than 0.05 A since the previous step.
#   Nmoved      : Number of atoms displaced by more than 0.05 A since the previous step.
#   dWall(s)    : Wall time of this step.
#   Wall(s)     : Total wall time since simulation start.
#   CPU(s)      : Total CPU time (Wall(s) x 8 CPUs).

Step dT(s)        T(s)         E(eV)         Ea(eV)    Ref k_evt(ps-1)  k_tot(ps-1)  drmax(A) drtot(A) Nmoved dWall(s) Wall(s) CPU(s)
-------------------------------------------------------------------------------------------------------------------------------------
0    0.000000e+00 0.000000e+00                                                                                         0.68    5.42
1    8.003613e-04 8.003613e-04 -7243.3734964 0.6751224 0   4.554485e-11 5.465394e-10 2.51     2.51     1      9.57     11.15   89.22
2    2.061422e-03 2.861783e-03 -7243.3734964 0.6751222 0   4.554519e-11 5.465427e-10 2.51     2.51     1      2.23     13.58   108.65
...
100  9.316381e-05 2.046002e-01 -7243.3734964 0.6751221 0   4.554535e-11 5.465428e-10 2.51     2.51     1      2.20     274.25  2194.01
\end{lstlisting}
\caption{Example of the progress tracking file written by pyKMC for the
simulation of Fig.~\ref{fig:input_example}. The header describes each
column, one line is written per KMC step.}
\label{fig:output_example}
\end{figure}

\begin{figure}[htbp]
\centering
\begin{lstlisting}[style=term, breaklines=false,
                   basicstyle=\ttfamily\fontsize{6.5}{6.5}\selectfont]
#Actif Events Informations File
    #Type: The central atom's type.
    #Central Atom: Index of the central atom of the event.
    #Ref Event: Index of reference event in the reference table.
    #dE forward: Energy barrier of the forward reaction (eV).
    #dE backward: Energy barrier of the backward reaction (eV).
    #dE asym: |dE forward - dE backward| (eV).
    #k: rate of the forward reaction (ps-1)
    #dra_i: displacement between the initial positions and the saddle positions.
    #dra_f: displacement between the final positions and the saddle positions.
    #Refined: - T : The event has been refined.
    #         - F : The event has not been refined.

#Step: 1
========== Applicable Events (Selected=11) ==========
   Types  Central Atom  Ref Event  dE forward  dE backward   dE asym             k     dra_i     dra_f Refined
0     Cu           910          0    0.675122     0.675125  0.000003  4.554510e-11  1.254241  1.254241       T
1     Cu          1169          0    0.675122     0.675125  0.000003  4.554505e-11  1.254241  1.254241       T
2     Cu           915          0    0.675122     0.675125  0.000003  4.554501e-11  1.254241  1.254241       T
...
11    Cu          1166          0    0.675122     0.675125  0.000003  4.554485e-11  1.254241  1.254241       T
12    Cu           883          1    4.214092     0.175464  4.038628  1.608207e-70  2.912932  0.495281       F
13    Cu           883          1    4.214092     0.175464  4.038628  1.608207e-70  2.912932  0.495281       F
...
35    Cu          1170          1    4.214092     0.175464  4.038628  1.608207e-70  2.912932  0.495281       F
...
#Step: 100
========== Applicable Events (Selected=0) ==========
   Types  Central Atom  Ref Event  dE forward  dE backward   dE asym             k     dra_i     dra_f Refined
0     Cu          1828          0    0.675122     0.675125  0.000003  4.554535e-11  1.254241  1.254241       T
1     Cu          1831          0    0.675122     0.675125  0.000003  4.554535e-11  1.254241  1.254241       T
...
11    Cu          1798          0    0.675122     0.675125  0.000003  4.554493e-11  1.254241  1.254241       T
12    Cu             5          1    4.214092     0.175464  4.038628  1.608207e-70  2.912932  0.495281       F
...
35    Cu          1834          1    4.214092     0.175464  4.038628  1.608207e-70  2.912932  0.495281       F
\end{lstlisting}
\caption{Example of the active events file written by pyKMC for the
simulation of Fig.~\ref{fig:input_example}. At each KMC step, all applicable
events are listed with their central atom, the reference event they derive
from, their forward and backward barriers, rate constant, displacements and
refinement status. \texttt{Selected} gives the index of the event executed
at that step.}
\label{fig:events_example}
\end{figure}

\begin{figure}[htbp]
\centering
\begin{minipage}[t]{0.48\linewidth}
\begin{lstlisting}[style=term, breaklines=false,
                   basicstyle=\ttfamily\fontsize{6.5}{7.5}\selectfont]
---
step: 1
atomic_environment_info:
  total_atomic_environments_encounter: 2
  n_current_atomic_environments: 2
  n_new_atomic_environments: 1
reference_event_searches_info:
  total_event_searches: 10
  n_successes: 3
  n_fails:
    no_event_found: 7
    minima_not_matching_positions: 0
valid_event_info:
  n_valid_events: 2
  invalid_events:
    dE > emax_event: 0
    dE < emin_event: 0
    dE inverse < emin_event: 0
    Event asymmetric: 0
    Event already in reference table: 1
refinements_info:
  n_attempts: 36
  n_sucesses: 36
  n_fails:
    no_match_found:
      n: 0
    matching_score_>_matching_threshold:
      n: 0
    invalid_dE:
      n: 0
    invalid_minima:
      n: 0
    event_not_found:
      n: 0
\end{lstlisting}
\end{minipage}\hfill
\begin{minipage}[t]{0.48\linewidth}
\begin{lstlisting}[style=term, breaklines=false,
                   basicstyle=\ttfamily\fontsize{6.5}{7.5}\selectfont]
...
---
step: 100
atomic_environment_info:
  total_atomic_environments_encounter: 2
  n_current_atomic_environments: 2
  n_new_atomic_environments: 0
reference_event_searches_info:
  total_event_searches: 0
  n_successes: 0
  n_fails:
    no_event_found: 0
    minima_not_matching_positions: 0
valid_event_info:
  n_valid_events: 0
  invalid_events:
    dE > emax_event: 0
    dE < emin_event: 0
    dE inverse < emin_event: 0
    Event asymmetric: 0
    Event already in reference table: 0
refinements_info:
  n_attempts: 36
  n_sucesses: 36
  n_fails:
    no_match_found:
      n: 0
    matching_score_>_matching_threshold:
      n: 0
    invalid_dE:
      n: 0
    invalid_minima:
      n: 0
    event_not_found:
      n: 0
\end{lstlisting}
\end{minipage}
\caption{Example of the YAML statistics file written by pyKMC for the
simulation of Fig.~\ref{fig:input_example}, at the first (left) and last
(right) KMC steps. For each step, the file reports the number of atomic
environments encountered, the outcome of reference event searches, the
number of valid events and the reasons for rejection, and the outcome of
event refinements. At step 100, no new atomic environment is found, so no
search is performed and all 36 events are obtained by refinement of existing
reference events.}
\label{fig:info_example}
\end{figure}

\end{document}